\documentclass[10pt,aps,prd,onecolumn,nofootinbib,superscriptaddress]{revtex4-2}
\usepackage[utf8]{inputenc}
\usepackage[T1]{fontenc}
\usepackage{amsmath,amssymb,amsfonts,bm,mathtools}
\usepackage{graphicx}
\usepackage{hyperref}
\usepackage{physics}
\usepackage{xcolor}
\hypersetup{colorlinks=true,citecolor=blue,linkcolor=red,urlcolor=blue}
\usepackage{framed}
\usepackage{booktabs}
\usepackage{tabularx}
\usepackage{adjustbox}
\usepackage{array}
\usepackage{multirow}
\usepackage{tikz}
\usetikzlibrary{positioning,shapes,arrows}

\begin{document}
\newcommand{\blue}[1]{\textcolor{blue}{#1}}
\newcommand{\new}{\blue}
\newcommand{\green}[1]{\textcolor{green}{#1}}
\newcommand{\modif}{\green}
\newcommand{\red}[1]{\textcolor{red}{#1}}
\newcommand{\attention}{\red}

\title{Quasi-normal modes, gravitational-wave response, and tidal deformability of neutron stars with a piecewise van der Waals--polytropic equation of state}

\author{S. D. Campos}\email{sergiodc@ufscar.br}
\author{P. H. F. Arruda}\email{pedroforner@tutamail.com}
\affiliation{Applied Mathematics Laboratory-CCTS/DFQM, Federal University of São Carlos, Rodovia João Leme dos Santos, km 110, CEP 18052780, São Paulo, Brazil}

\begin{abstract}
We study quadrupolar quasi-normal modes ($f$ and $p_1$--$p_3$) of $1.4\,M_\odot$ neutron stars described by a piecewise van der Waals--polytropic equation of state, together with their normalized gravitational-wave response, static tidal deformability, and conditional electromagnetic energy scales. We compare two representative configurations with $M_{\max}\simeq2\,M_\odot$ but distinct internal stratification: a larger-radius star with a broad core--crust transition layer (Regime~1) and a more compact star with a narrow layer (Regime~2). The fundamental modes lie at $1.4$--$1.7$~kHz and damp within a fraction of a second, whereas the pressure modes are far longer-lived and do not shift uniformly with compactness. A sensitivity analysis shows that the transition layer acts as a nearly discontinuous density jump, whose placement shifts the low-order $p$-mode frequencies by up to $\sim10$--$12\%$ and can reverse the $p_2$ ordering between the two regimes. The fundamental modes carry the largest normalized radiative amplitudes, and finite signal durations or an additional transition-weighted damping channel suppress the spectral dominance of the long-lived pressure modes, differently in Regime~1 and Regime~2. The tidal deformabilities differ by approximately a factor of two, primarily due to variations in compactness: Regime~1 is disfavored by GW170817, while Regime~2 is marginally above its $90\%$ upper bound. The electromagnetic energy scales remain dependent on the assumed coupling and conversion efficiency.
\end{abstract}

\maketitle

\section{Introduction}

Neutron stars (NSs) compress matter beyond nuclear saturation density ($n_{\rm sat}\simeq 0.16\,\mathrm{fm}^{-3}$, $\varepsilon_0\simeq 150\,\mathrm{MeV\,fm^{-3}}$~\cite{lattimer.2007}), where exotic phases such as meson condensates~\cite{migdal.1972a,migdal.1972b,mannarelli.2019} or deconfined quark matter~\cite{rajagopal.2001,alford.2008,anglani.2014} may emerge. Multimessenger observations now constrain this cold supranuclear equation of state (EOS) along complementary fronts~\cite{ando.2013,Abbott2017_MM,radice.2018,meszaros.2019,pang.2023,mcenery.2019,abac2026}: gravitational-wave (GW) binary inspirals (GW170817 and GW190425~\cite{Abbott2017_GW170817,abbott.2020b}) bound component masses and tidal deformabilities~\cite{flannagan2008,Hinderer_2008,chatziioannou.2020,soumi.2018,hinderer.2016}, X-ray pulse-profile modeling by NICER constrains masses and radii~\cite{miller.2019,miller.2021,riley.2019,riley.2021}, electromagnetic (EM) counterparts trace $r$-process ejecta and post-merger dissipation~\cite{kasen.2017,horowitz2019,RevModPhys.93.015002,rosswog.2024}, and heavy radio pulsars ($M\approx 2.0\,M_\odot$~\cite{antoniadis2013,cromartie.2019,fonseca2021,salmi.2024}) demand high-density stiffness~\cite{demorest.2010} while GW170817 favors moderate $1.4\,M_\odot$ radii~\cite{abbott.2018b,abbott.2019b,lattimer.2021}.

Beyond static structure, non-radial quasi-normal modes (QNMs) excited during binary inspirals, starquakes, or supernovae~\cite{kokkotas.1999,chirenti.2017,franco.2000,tsang.2012} carry direct imprints of the internal density and sound-speed stratification. Sharp features in that stratification (like density discontinuities or narrow regions of reduced sound speed) are known to reshape the spectrum~\cite{sotani2002}, but how a smooth, finite-width matching layer redistributes $p$-mode energy, and how robust that redistribution is to the way the layer is constructed, has received less attention. In Ref.~\cite{arrudacampos2026}, we introduced a piecewise van der Waals (vdW)--polytropic EOS in which a vdW-type core is joined to a polytropic crust through a $C^2$ transition layer, while remaining tractable in general relativity. Here we use two contrasting $1.4\,M_\odot$ realizations of this framework, one with a broad, deep transition layer and one with a compact core and a thin, shallow layer, to show that the location of the layer controls where the $p$ modes are localized, and through it their gravitational damping times and the resulting ringdown hierarchy. We follow these effects into multimessenger observables: GW ringdown response, static tidal deformability $\Lambda_{1.4}$, and conditional EM energy-budget scales driven by internal mode dissipation (as distinct from radiative-transfer modeling of dynamical kilonova ejecta). We also quantify how strongly the $p$-mode spectrum depends on the matching prescription.

The paper is organized as follows. Section~\ref{sec:EOS} formulates the piecewise EOS, and Sec.~\ref{sec:TOV} constructs the $C^2$ equilibrium stellar models. Section~\ref{sec:oscillations} sets up the relativistic non-radial perturbation system and surface matching to the exterior Zerilli equation, with numerical regularization deferred to Appendix~\ref{app:normalization_fourier}. Sections~\ref{sec:QNM_results} and~\ref{sec:GW_Zerilli_amplitude} present the QNM spectra and normalized GW waveforms/spectra, while Sec.~\ref{sec:EM} and Appendix~\ref{app:two_channel_algebra} analyze sensitivity to an additional phenomenological damping channel. Section~\ref{sec:observables} translates these results into static tidal observables ($\Lambda_{1.4}$) and conditional EM power/energy scales, and Sec.~\ref{sec:conclusions} summarizes our conclusions. Appendix~\ref{app:matching} assesses the spectrum's sensitivity to the matching prescription.


\section{Piecewise EOS}
\label{sec:EOS}

We consider cold, static, electrically neutral nuclear matter in $\beta$-equilibrium governed by a barotropic EOS $p=p(\varepsilon)$. Normalizing by the nuclear saturation scale $\varepsilon_0=\rho_0 c^2\simeq 151.459\,\mathrm{MeV\,fm^{-3}}$ ($\rho_0=2.7\times 10^{14}\,\mathrm{g\,cm^{-3}}$), we define dimensionless density and pressure variables
\begin{equation}
x=\frac{\varepsilon}{\varepsilon_0},\qquad \hat p=\frac{p}{\varepsilon_0},
\label{eq:eos_normalization}
\end{equation}
so $c_s^2=dp/d\varepsilon=d\hat p/dx$ and $d^2p/d\varepsilon^2=\varepsilon_0^{-1}d^2\hat p/dx^2$. Throughout the relativistic structure and oscillation calculations below, we use geometrized units ($G=c=1$), where energy density and pressure have units of $\mathrm{km}^{-2}$ via $\varepsilon_0=L_0^{-2}$ with canonical length scale $L_0=70.62134\,\mathrm{km}$. All parameters $(\alpha_i,\beta_i,\tau_i,\sigma_i)$ in Table~\ref{tab:regime_statistics} are dimensionless.

In the core ($x\ge x_+>1$), nuclear interactions are motivated by Walecka-type relativistic mean-field (RMF) theory~\cite{walecka.1974,serot.1997} with an effective excluded-volume fraction $\Phi(n_B)=1-n_B/n_0$~\cite{typel.2016,sun.2002}. Using the non-relativistic guide limit $\varepsilon\simeq m_B n_B$ ($\varepsilon_0\simeq m_B n_0$), the available-volume scaling $n_B^*/n_0\simeq (\varepsilon_0/\varepsilon-1)^{-1}$ motivates the excluded-volume pressure term
\begin{equation}
p_{\rm core}^{({\rm ev})}(\varepsilon)
= \frac{\varepsilon_0\alpha_1}{\varepsilon_0/\varepsilon-1}
  \left(\frac{\varepsilon}{\varepsilon_0}\right)^{\tau_1},
\label{eq:p_core_vdw_like}
\end{equation}
while an effective high-density interaction energy density $U_{\rm int}(n_B)=c_1 n_B^{\kappa_1}$, with thermodynamic pressure $p_{\rm int}=n_B\,dU_{\rm int}/dn_B - U_{\rm int}=(\kappa_1-1)c_1 n_B^{\kappa_1}$, parameterizes as
\begin{equation}
p_{\rm core}^{({\rm int})}(\varepsilon)
= \varepsilon_0\beta_1\left(\frac{\varepsilon}{\varepsilon_0}\right)^{\sigma_1},
\qquad \sigma_1\simeq\kappa_1.
\label{eq:p_core_int}
\end{equation}

Summing both contributions gives the piecewise core EOS~\cite{arrudacampos2026}
\begin{equation}
p_{\rm core}(\varepsilon)
= \frac{\varepsilon_0\alpha_1}{\varepsilon_0/\varepsilon-1}
  \left(\frac{\varepsilon}{\varepsilon_0}\right)^{\tau_1}
+ \varepsilon_0\beta_1\left(\frac{\varepsilon}{\varepsilon_0}\right)^{\sigma_1},
\qquad x\ge x_+>1,
\label{eq:core}
\end{equation}
where $(\alpha_1,\beta_1,\tau_1,\sigma_1)$ are effective macroscopic parameters that absorb deviations from $\varepsilon\simeq m_B n_B$ and density-dependent rearrangement shifts in the chemical potential $\mu_B=d\varepsilon/dn_B$~\cite{typel.2016,sun.2002}; note that above $\varepsilon_0$, $1/(x^{-1}-1)<0$ so $\alpha_1>0$ yields a negative softening pressure contribution away from the pole $x=1$ (kept outside the domain $x\ge x_+>1$). Local mechanical stability and causality are enforced directly on the assembled EOS:
\begin{equation}
0 \le c_s^2 = \frac{dp}{d\varepsilon} = \frac{d\hat p}{dx} \le 1.
\label{eq:causality_tov}
\end{equation}

In the crust ($0\le x\le x_-<1$), cold degenerate nucleons and electrons~\cite{bps.1971,shapiro.1983} combined with effective lattice and elastic energy-density terms $U_{\rm latt}(n_B)=c_2 n_B^{\kappa_2}$~\cite{baym1971,horowitz2008} yield a two-term polytropic relation
\begin{equation}
p_{\rm crust}(\varepsilon)
= \varepsilon_0\alpha_2\left(\frac{\varepsilon}{\varepsilon_0}\right)^{\tau_2}
+ \varepsilon_0\beta_2\left(\frac{\varepsilon}{\varepsilon_0}\right)^{\sigma_2},
\qquad 0\le x\le x_-<1.
\label{eq:crust}
\end{equation}

Both equations~\eqref{eq:core} and~\eqref{eq:crust} are macroscopic parametric forms motivated by Ref.~\cite{arrudacampos2026}, not first-principles microphysical EOSs. The core branch controls the high-density stiffness and maximum mass, the crust branch controls the outer compressibility and radius, and the transition layer in Sec.~\ref{sec:TOV} joins them.

To classify core behavior analytically, solving $d\hat p_{\rm core}/dx=d^2\hat p_{\rm core}/dx^2=0$ in the nondegenerate case yields candidate critical densities
\begin{equation}
x_c = \frac{\sigma_1(2\tau_1+1)-2\tau_1(\tau_1+1)+1\pm\sqrt{\Delta}}
           {2\tau_1(\sigma_1-\tau_1)},
\label{eq:critico}
\end{equation}
with discriminant $\Delta=(\sigma_1+1)^2-4\tau_1(\tau_1-\sigma_1+1)\ge 0$. For $\tau_1>0$, real roots require
\begin{equation}
\sigma_1 \le -1-2\tau_1-2\sqrt{2\tau_1(\tau_1+1)}
\quad\text{or}\quad
\sigma_1 \ge -1-2\tau_1+2\sqrt{2\tau_1(\tau_1+1)},
\label{eq:inel_above}
\end{equation}
together with $x_c\ge x_+>1$ and $\beta_1/\alpha_1=-x_c^{\tau_1-\sigma_1+1}(\tau_1+1-\tau_1 x_c)/[\sigma_1(1-x_c)^2]$. Sampling the upper branch of equation~\eqref{eq:inel_above} defines two EOS regimes~\cite{arrudacampos2026}: Regime~1 ($0<\tau_1\lesssim 0.142$, $\sigma_1<0$, negative interaction slope $\beta_1\sigma_1 x^{\sigma_1-1}<0$) and Regime~2 ($0.143\lesssim\tau_1\lesssim 0.207$, $\sigma_1>0$, positive slope), represented at $1.4\,M_\odot$ by configurations R1 and R2, respectively (Sec.~\ref{sec:TOV}). Direct evaluation of the core sound speed
\begin{equation}
c_{s,\rm core}^2 = \frac{d\hat p_{\rm core}}{dx}
= \frac{\alpha_1 x^{\tau_1}[(\tau_1+1)-\tau_1 x]}{(1-x)^2} + \beta_1\sigma_1 x^{\sigma_1-1}
\label{eq:core_sound_speed}
\end{equation}
shows that neither background undergoes a critical event: R1 has only negative roots ($-185.29$ and $-1.345$), while R2's positive root $x_c=10.793$ lies above its central density ($2.4786$) and requires $\beta_1/\alpha_1=0.00140$ instead of the actual $2.145$. Along the crust branch, all four parameters of the representative models R1 and R2 are positive, keeping $d\hat p_{\rm crust}/dx>0$ everywhere; the two polytropic terms balance in pressure at $x_{\rm eq}=(\beta_2/\alpha_2)^{1/(\tau_2-\sigma_2)}$ ($0.00326$ in R1 and $0.9288$ in R2, corresponding to $r_{\rm eq}/R\simeq 0.9983$ and $0.9741$).

Consequently, $c_s^2>0$ on the whole integration domain without an artificial floor: in the core because no critical root is crossed below $x_{\rm center}$, in the transition layer because of the search margin $c_s^2\ge\delta$ (Sec.~\ref{sec:TOV}), and in the crust because all four crust parameters are positive, so that $c_s^2\to0$ only as $x\to0$ (since $\min(\tau_2,\sigma_2)>1$). The resulting $1/c_s^2$ factors are removed analytically by the integration variable $\zeta=\sqrt{\ln(x_{\rm center}/x)}$ (Appendix~\ref{app:normalization_fourier}).

\section{Equilibrium stellar models}
\label{sec:TOV}

Static, spherically symmetric equilibrium configurations obey the Tolman--Oppenheimer--Volkoff (TOV) equations
\begin{align}
\frac{dp}{dr} &= -\frac{(\varepsilon+p)(m+4\pi r^3 p)}{r^2(1-2m/r)},
\label{eq:TOV_p} \\
\frac{dm}{dr} &= 4\pi r^2\varepsilon,
\label{eq:TOV_M}
\end{align}
with $m(0)=0$, $p(0)=p_{\rm center}$, stellar surface $p(R)=0$, and total gravitational mass $M=m(R)$. Following the general interpolation strategy of Baym \emph{et al.}~\cite{baym2018} (here applied directly in $x$ rather than chemical potential), we join the crust ($x\le x_-$) and core ($x\ge x_+$) smoothly across a finite transition interval $x_-\le x\le x_+$ via a quintic Hermite bridge~\cite{swesty1996,nozawa1998}:
\begin{equation}
\hat p(x)=
\begin{cases}
\hat p_{\rm crust}(x), & x\le x_-,\\[2mm]
\hat p_{\rm H}(s)=\sum_{k=0}^5 a_k s^k, & x_-<x<x_+,\\[2mm]
\hat p_{\rm core}(x), & x\ge x_+,
\end{cases}
\qquad
s = \frac{x-x_-}{x_+-x_-}\in[0,1].
\label{eq:eos_hermite}
\end{equation}

The six coefficients $a_k$ are uniquely determined by matching $\hat p$, $d\hat p/dx$, and $d^2\hat p/dx^2$ ($C^2$ continuity) at both endpoints $x_\mp$. For each EOS parameter set, $(x_-,x_+)$ minimizes the transition width $\Delta x_{\rm tr}=x_+-x_-$ subject to causality~\eqref{eq:causality_tov} (with $c_s^2\ge\delta=10^{-9}$ as a constrained-search margin, without imposing any numerical floor during integration). Because minimizing $\Delta x_{\rm tr}$ can push solutions near the lower stability boundary, positive sub-unity minima in $c_s^2$ arise as features of the $C^2$ bridge rather than microscopic predictions. Appendix~\ref{app:matching} shows that their depth does not affect the mode frequencies, whereas the location of $(x_-,x_+)$ does. Spatially, $x_+$ maps to the inner edge $r_+$ and $x_-$ to the outer edge $r_-$, giving a fractional transition thickness $\Delta r_{\rm tr}/R=(r_--r_+)/R$.

From $639{,}423$ sampled parameter sets, $221{,}048$ satisfied admissibility, $197{,}395$ reached a certified $M_{\max}$, and $15$ representative configurations were selected in each regime: R1 (broad transition layer allowed) and R2 (compact core with $\Delta r_{\rm tr}/R\simeq 0.20$). The two canonical $1.4\,M_\odot$ backgrounds used throughout this study are R1 with $(x_-,x_+)=(0.99999999,\,1.3482441711425783)$ ($r_+/R\simeq 0.43$, $R=13.41\,\mathrm{km}$, $M_{\max}=2.031\,M_\odot$) and R2 with $(x_-,x_+)=(0.9494465595019536,\,1.62765625)$ ($r_+/R\simeq 0.77$, $R=11.69\,\mathrm{km}$, $M_{\max}=2.068\,M_\odot$). Both families achieve $M_{\max}>2\,M_\odot$, indicating that maximum mass alone does not determine internal stellar geometry. Table~\ref{tab:regime_statistics} provides an overview of the parameter families. R1 and R2 are selected to contrast two distinct internal stratifications---a broad, deep matching layer and a compact core with a thin, shallow layer---rather than as candidate nuclear-matter EOSs; their observables show how the location and width of the matching layer influence the oscillation spectrum.

\begin{table}[!htbp]
\begingroup
\small
\setlength{\tabcolsep}{3pt}
\renewcommand{\arraystretch}{0.92}
\begin{ruledtabular}
\begin{tabular}{@{}cccccccc@{}}
\multicolumn{8}{c}{
\textbf{R1: softening branch}
\quad $(N_{\rm ens}=15)$
}
\\[2pt]
\multicolumn{2}{c}{$M_{\max}/M_\odot$} &
\multicolumn{2}{c}{$R_{1.4}$ (km)} &
\multicolumn{2}{c}{$x_{1.4}$} &
\multicolumn{2}{c}{$r_{+,1.4}$ (km)}
\\
\multicolumn{2}{c}{$2.03\pm0.09$} &
\multicolumn{2}{c}{$13.41\pm0.16$} &
\multicolumn{2}{c}{$1.41\pm0.12$} &
\multicolumn{2}{c}{$5.75\pm1.26$}
\\[2pt]
\hline
$\alpha_1$ & $\beta_1$ & $\tau_1$ & $\sigma_1$ &
$\alpha_2$ & $\beta_2$ & $\tau_2$ & $\sigma_2$
\\[-1pt]
{\scriptsize $0.095\pm0.060$} &
{\scriptsize $0.505\pm0.139$} &
{\scriptsize $0.059\pm0.004$} &
{\scriptsize $-0.018\pm0.007$} &
{\scriptsize $0.013\pm0.002$} &
{\scriptsize $(1.4\pm8.1)\times10^{-4}$} &
{\scriptsize $1.99\pm0.19$} &
{\scriptsize $1.19\pm0.10$}
\\[2pt]
\hline
\multicolumn{8}{c}{
\textbf{R2: stiff high-density branch}
\quad $(N_{\rm ens}=15)$
}
\\[2pt]
\multicolumn{2}{c}{$M_{\max}/M_\odot$} &
\multicolumn{2}{c}{$R_{1.4}$ (km)} &
\multicolumn{2}{c}{$x_{1.4}$} &
\multicolumn{2}{c}{$r_{+,1.4}$ (km)}
\\
\multicolumn{2}{c}{$2.07\pm0.05$} &
\multicolumn{2}{c}{$11.69\pm0.25$} &
\multicolumn{2}{c}{$2.48\pm0.19$} &
\multicolumn{2}{c}{$8.99\pm0.49$}
\\[2pt]
\hline
$\alpha_1$ & $\beta_1$ & $\tau_1$ & $\sigma_1$ &
$\alpha_2$ & $\beta_2$ & $\tau_2$ & $\sigma_2$
\\[-1pt]
{\scriptsize $0.042\pm0.011$} &
{\scriptsize $0.090\pm0.009$} &
{\scriptsize $0.173\pm0.009$} &
{\scriptsize $1.653\pm0.050$} &
{\scriptsize $0.010\pm0.066$} &
{\scriptsize $0.004\pm0.002$} &
{\scriptsize $17.07\pm4.39$} &
{\scriptsize $4.43\pm1.14$}
\\
\end{tabular}
\end{ruledtabular}
\caption{\label{tab:regime_statistics}Dimensionless EOS parameters and NS properties of the two regimes. Upper rows: maximum mass and, at $1.4\,M_\odot$, radius $R_{1.4}$, normalized central energy density $x_{1.4}=\varepsilon_{\rm center}/\varepsilon_0$, and inner transition radius $r_{+,1.4}$. Lower rows: core [equation~\eqref{eq:core}] and crust [equation~\eqref{eq:crust}] parameters. Each entry gives the value of the representative model followed by the sample standard deviation over the $N_{\rm ens}=15$ selected configurations, which characterizes the family spread, not a statistical error.}
\endgroup
\end{table}

\begin{figure}[!htbp]
\centering
\includegraphics[width=0.82\columnwidth]{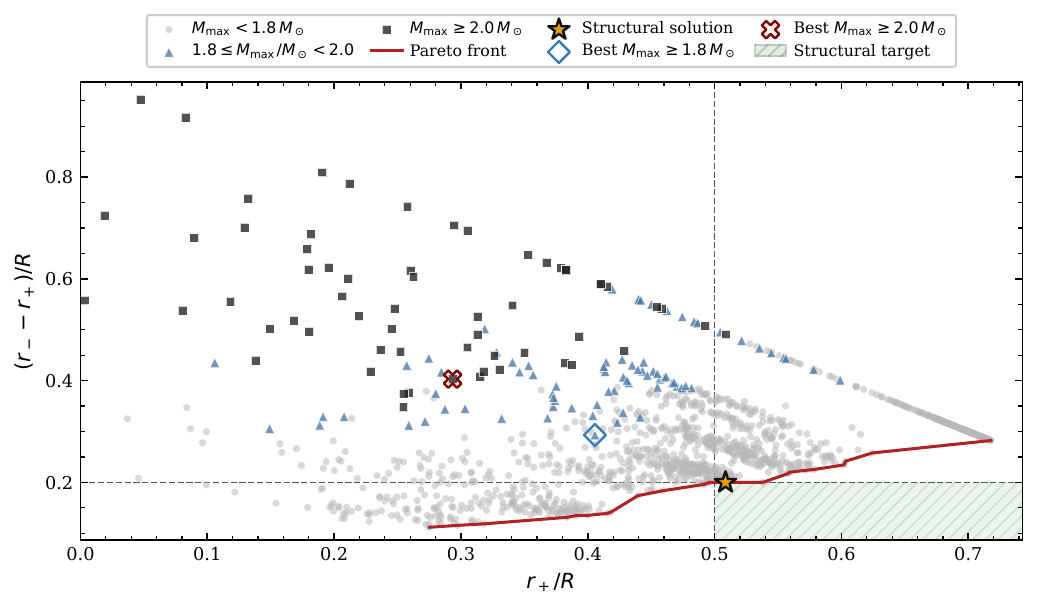}
\caption{Geometrical trade-off in R1 between the normalized core boundary $r_+/R$ (horizontal axis) and transition-layer thickness $\Delta r_{\rm tr}/R=(r_--r_+)/R$ (vertical axis). Points represent $1.4\,M_\odot$ admissible R1 models colored by maximum supported mass $M_{\max}/M_\odot$, while the red curve traces the Pareto frontier balancing core compactness against matching-layer width. The shaded window marks the reference compact-core, thin-transition domain ($r_+/R\ge 0.50$, $\Delta r_{\rm tr}/R\le 0.20$).}
\label{fig:structural_pareto}
\end{figure}

Table~\ref{tab:regime_statistics} shows that both regimes achieve comparable maximum masses ($M_{\max}=2.03\pm0.09\,M_\odot$ in R1 versus $2.07\pm0.05\,M_\odot$ in R2), yet populate distinct macroscopic branches at $1.4\,M_\odot$. Specifically, R1 yields systematically larger stellar radii and lower central compression ($R_{1.4}=13.41\pm0.16\,\mathrm{km}$, $x_{1.4}=1.41\pm0.12$, and $r_{+,1.4}=5.75\pm1.26\,\mathrm{km}$), whereas R2 produces more compact equilibria with substantially larger homogeneous cores ($R_{1.4}=11.69\pm0.25\,\mathrm{km}$, $x_{1.4}=2.48\pm0.19$, and $r_{+,1.4}=8.99\pm0.49\,\mathrm{km}$). Table~\ref{tab:regime_statistics} also indicates parameter degeneracies across the ensembles, particularly in the subdominant crust coefficients $\beta_2$ (R1) and $\alpha_2$ (R2)\footnote{Full-precision parameters for the canonical R1 and R2 configurations are given in Appendix~\ref{app:matching}; full ensemble tables are available from the authors upon request.}. Because the core boundary $r_{+,1.4}$ exhibits wide spread along R1, Fig.~\ref{fig:structural_pareto} examines the resulting geometric trade-off across admissible R1 models.

\begin{figure}[!htbp]
\centering
\includegraphics[width=0.95\textwidth]{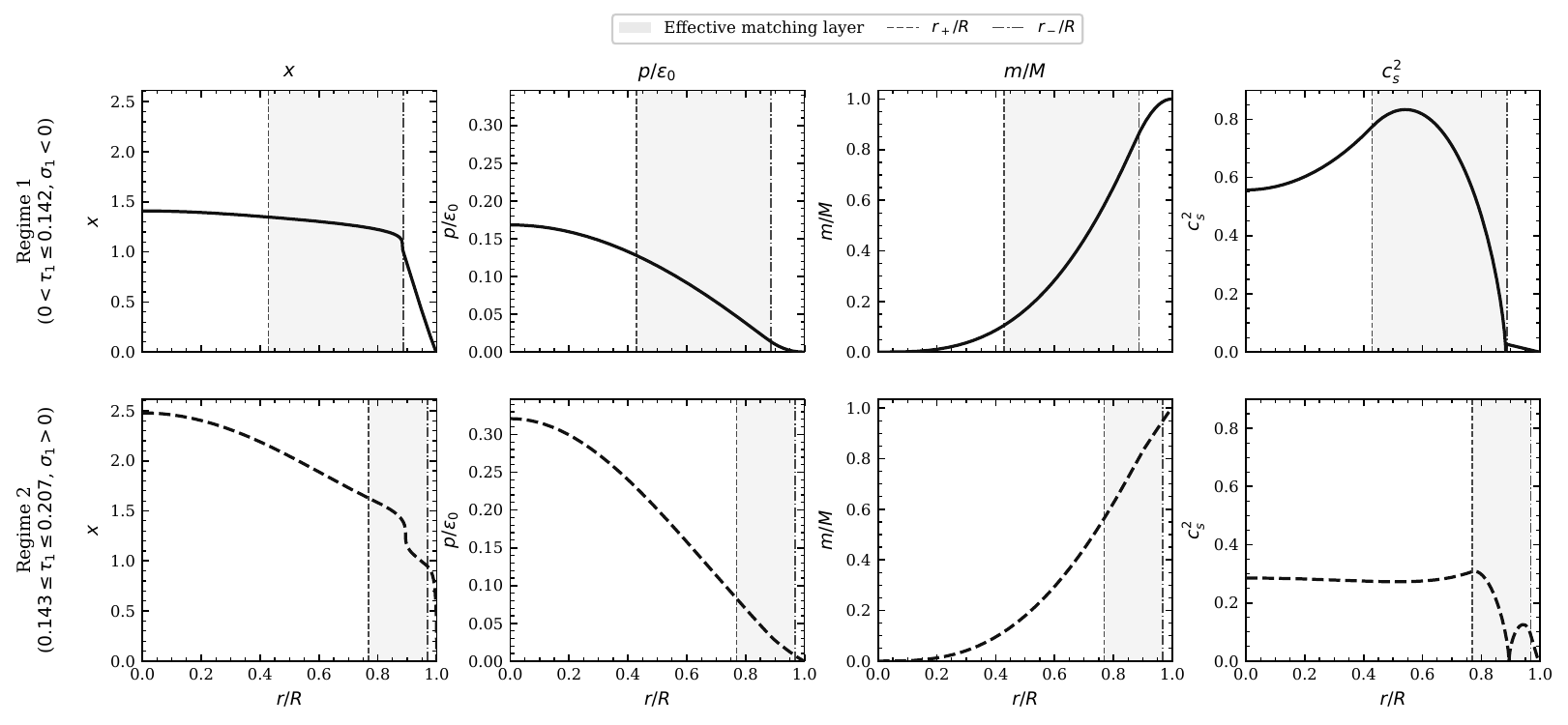}
\caption{Internal radial structure of the canonical $1.4\,M_\odot$ equilibrium configurations R1 (top row) and R2 (bottom row) as functions of normalized radius $r/R$. Panels display normalized energy density $x=\varepsilon/\varepsilon_0$, normalized pressure $p/\varepsilon_0$, enclosed gravitational mass fraction $m(r)/M$, and adiabatic squared sound speed $c_s^2=dp/d\varepsilon$. Vertical dashed lines mark the boundaries $(r_+,r_-)$ of the Hermite transition layer.}
\label{fig:internal_structure}
\end{figure}

Along the Pareto frontier in Fig.~\ref{fig:structural_pareto}, R1 equilibria populate a clear structural trade-off driven by $\sigma_1<0$: supporting a high $M_{\max}$ while maintaining causality and stability forces these configurations outside the reference compact-core, thin-transition window ($r_+/R\ge 0.50$, $\Delta r_{\rm tr}/R\le 0.20$). Consequently, the admissible R1 models require a broad transition shell ($\Delta r_{\rm tr}/R$ up to $\sim0.55$, with $\Delta r_{\rm tr}/R\simeq0.458$ and $r_-/R\simeq0.89$ in the canonical case) paired with a reduced homogeneous core ($r_+/R\lesssim0.45$, canonically $r_+/R\simeq0.43$). By contrast, R2 ($\sigma_1>0$) sits cleanly inside that compact-core window at $r_+/R\simeq0.77$ and $\Delta r_{\rm tr}/R\simeq0.20$ ($r_-/R\simeq0.97$). To illustrate how these opposing geometries shape internal stratification, Fig.~\ref{fig:internal_structure} compares the radial profiles of the canonical $1.4\,M_\odot$ R1 and R2 configurations.

As shown in Fig.~\ref{fig:internal_structure}, R1 accommodates an extended, gradual decline in $x=\varepsilon/\varepsilon_0$ and $p/\varepsilon_0$ across its wide Hermite interval $[r_+,r_-]$, with the enclosed mass fraction $m(r)/M$ continuing to accumulate smoothly through the matching layer. Conversely, R2 concentrates most of its gravitational mass within the uniform core ($r<r_+$) and confines the entire density and pressure falloff to a thin outer shell near $r/R\in[0.77,0.97]$. Inside the Hermite bridge, $c_s^2$ reaches deep but positive minima near the search bound ($28$ of the $30$ selected models dip below $10^{-6}$):
\begin{equation}
\begin{aligned}
c_{s,\min}^2(\mathrm{R2}) &\simeq 6.71\times 10^{-9}\quad (x=1.26389,\; r/R\simeq 0.89415), \\
c_{s,\min}^2(\mathrm{R1}) &= 9.9022\times 10^{-9}\quad (x=1.07056),
\end{aligned}
\label{eq:cs2_min_R2}
\end{equation}
compared with boundary values $(0.02672,\,0.7740)$ in R1 and $(0.08865,\,0.3075)$ in R2. Table~\ref{tab:eos_comparison} places R1 ($R_{1.4}=13.41\,\mathrm{km}$, comparable to DD2) and R2 ($R_{1.4}=11.69\,\mathrm{km}$, close to SLy/SFHo) alongside standard microphysical EOSs and NICER ($11.5\text{--}14.3\,\mathrm{km}$ for PSR~J0030+0451~\cite{riley.2019,miller.2019}) and GW170817 ($R_{1.4}=11.9\pm 1.4\,\mathrm{km}$~\cite{abbott.2018b}) radius estimates.

\begin{table}[!htbp]
\centering
\begin{tabular}{lcccc}
\hline
\textbf{EOS} & Approach & $M_{\max}$\,($M_{\odot}$) & $R_{1.4}\,$ (km) & \textbf{Reference} \\
\hline
SLy   & Skyrme-Lyon & 2.05 & 11.7 & \cite{douchin2001} \\
APR4  & Akmal-Pandharipande-Ravenhall & 2.20 & 11.1 & \cite{akmal.1998} \\
DD2   & Density-Dependent RMF& 2.42 & 13.2 & \cite{typel2010} \\
SFHo  & RMF (Statistical)& 2.06 & 11.9 & \cite{steiner2013} \\
BSk21 & Skyrme (Brussels-Montreal)& 2.28 & 12.6 & \cite{goriely2010} \\
\hline
\end{tabular}
\caption{Maximum mass and canonical radius of representative nuclear-physics EOSs, for comparison with R1 and R2.}
\label{tab:eos_comparison}
\end{table}

\section{Non-radial oscillations and perturbation equations}
\label{sec:oscillations}

We examine linear polar oscillations for the representative R1 and R2 configurations introduced in Sec.~\ref{sec:TOV}. Each equilibrium model provides a fixed relativistic background for the evolution of fluid and spacetime perturbations. The analysis is restricted to the quadrupolar sector, $\ell=2$, focusing on the fundamental fluid mode $f$ and the first three pressure overtones, $p_1$, $p_2$, and $p_3$. For a non-rotating spherical NS, the frequencies do not depend on the azimuthal index; therefore, we set $m=2$ when specifying an individual perturbation.

In geometrized units, $G=c=1$, the equilibrium metric is
\cite{shapiro.1983}
\begin{equation}
ds^2=-e^{\nu(r)}dt^2+e^{\lambda(r)}dr^2+r^2d\Omega^2,
\end{equation}
where
\begin{equation}
e^{-\lambda(r)}=1-\frac{2m(r)}{r}.
\end{equation}

Here $m(r)$ is the enclosed gravitational mass ($m'=4\pi r^2\varepsilon$, $M=m(R)$) and $p'=-(\varepsilon+p)\nu'/2$, with
\begin{equation}
\nu'=\frac{2(m+4\pi r^3p)}{r(r-2m)}.
\end{equation}

A prime denotes differentiation with respect to $r$. At the surface, $p(R)=\varepsilon(R)=0$ for the adopted crust EOS, and matching to Schwarzschild determines the lapse normalization:
\begin{equation}
e^{\nu(R)}=e^{-\lambda(R)}=1-\frac{2M}{R}.
\end{equation}

We retain the general even-parity decomposition in the Regge--Wheeler gauge \cite{reggewheeler.1957},
\begin{equation}
\label{eq:matrix}
h_{\mu\nu}^{(\mathrm{even})}
=\sum_{\ell,m}
\begin{pmatrix}
e^\nu\mathcal{H}_0^{\ell m}&\mathcal{H}_1^{\ell m}&0&0\\
\mathcal{H}_1^{\ell m}&e^\lambda\mathcal{H}_2^{\ell m}&0&0\\
0&0&r^2\mathcal{K}^{\ell m}&0\\
0&0&0&r^2\sin^2\theta\,\mathcal{K}^{\ell m}
\end{pmatrix}
Y_{\ell m}(\theta,\phi)e^{i\omega t}.
\end{equation}

The amplitudes $\mathcal{H}_0,\,\mathcal{H}_1,\,\mathcal{H}_2,\,\mathcal{K}$ are connected to the Lindblom--Detweiler (LD) formulation \cite{lindblom.1983} through the conversion
\begin{equation}
\mathcal{H}_0=-r^\ell H_0,\qquad
\mathcal{H}_2=-r^\ell H_0,\qquad
\mathcal{H}_1=-i\omega r^{\ell+1}H_1,\qquad
\mathcal{K}=-r^\ell K,
\end{equation}
and hereafter the harmonic indices are suppressed. These relations preserve $\mathcal{H}_2=\mathcal{H}_0$ for a perfect fluid and do not rescale the eigenfrequency. The perturbations obey the same cold barotropic EOS as the equilibrium background. Their local compressional response is therefore determined by
\begin{equation}
\Gamma_1=\frac{\varepsilon+p}{p}\frac{dp}{d\varepsilon},
\qquad c_s^2=\frac{dp}{d\varepsilon},\qquad
\Gamma_1p=(\varepsilon+p)c_s^2.
\end{equation}

The derivative is evaluated on the branch (core, Hermite, or crust) corresponding to each radius, so the full sound-speed profile enters the perturbation equations; near the surface, $\Gamma_1\to\min(\tau_2,\sigma_2)$ and the finite combination $\Gamma_1p$ is used. We employ the nonsingular four-variable reduction of LD~\cite{detweiler.1985}, so the independent variables are
\begin{equation}
\label{eq:perturb}
\mathbf{Y}=(H_1,K,W,X)^{\mathsf T}.
\end{equation}

The fluid displacement is specified by
\begin{equation}
\xi^r=e^{-\lambda/2}r^{\ell-1}W Y_{\ell m}e^{i\omega t},
\qquad
\xi^A=-r^{\ell-2}V\,D^A Y_{\ell m}e^{i\omega t},
\end{equation}
where $A,B\in\{\theta,\phi\}$ label angular directions on the unit two-sphere $S^2$, with coordinates $x^A=(\theta,\phi)$ and metric
$\gamma_{AB}dx^A dx^B=d\theta^2+\sin^2\theta\,d\phi^2$. Here, $D_A$ denotes the covariant derivative associated with $\gamma_{AB}$, and indices are raised according to $D^A=\gamma^{AB}D_B$. Since the spherical harmonics $Y_{\ell m}$ are scalar functions on $S^2$, one has $D^A Y_{\ell m}=\gamma^{AB}\partial_B Y_{\ell m}$. The pressure variable is governed by $\Delta p=-r^\ell e^{-\nu/2}X Y_{\ell m}e^{i\omega t}$. Therefore, $W$ denotes the radial displacement amplitude with the explicit power of $r$ factored out, whereas $X$ describes the Lagrangian pressure perturbation. The metric perturbation $H_0$ and the tangential fluid displacement amplitude $V$ are not independent variables. Within the LD formulation, they are determined by the following algebraic relations\footnote{The $\omega^3$ factor printed in equation~(6) of LD~\cite{detweiler.1985} is a typographical error. We adopt the corrected $\omega^2$ dependence, as noted in equation~(7) of Andersson,
Kokkotas, and Schutz~\cite{andersson.1995}.}
\begin{align}
\nonumber (nr+3m+4\pi r^3p)H_0
&=8\pi r^3 e^{-\nu/2}X
-\left[\frac{\ell(\ell+1)}{2}(m+4\pi r^3p)
-\omega^2r^3e^{-\nu-\lambda}\right]H_1\\
&+\left[nr-\omega^2r^3e^{-\nu}
-\frac{e^\lambda}{r}(m+4\pi r^3p)(3m-r+4\pi r^3p)\right]K,\\
X&=\omega^2(\varepsilon+p)e^{-\nu/2}V
-\frac{p'}{r}e^{(\nu-\lambda)/2}W
+\frac{\varepsilon+p}{2}e^{\nu/2}H_0,
\end{align}
where $n=(\ell-1)(\ell+2)/2$. These relations allow $H_0$ and $V$ to be reconstructed algebraically from the independent variables $(H_1,K,W,X)$. The coupled fluid and metric perturbations are then governed by the first-order system
\begin{equation}
\begin{aligned}
H_1'={}&-\frac{\ell+1+2me^\lambda/r+4\pi r^2e^\lambda(p-\varepsilon)}{r}H_1
+\frac{e^\lambda}{r}\left[H_0+K-16\pi(\varepsilon+p)V\right],\\
K'={}&\frac{H_0}{r}+\frac{\ell(\ell+1)}{2r}H_1
-\left(\frac{\ell+1}{r}-\frac{\nu'}{2}\right)K
-\frac{8\pi(\varepsilon+p)e^{\lambda/2}}{r}W,\\
W'={}&-\frac{\ell+1}{r}W
+re^{\lambda/2}\left[\frac{e^{-\nu/2}X}{\Gamma_1p}
-\frac{\ell(\ell+1)}{r^2}V+\frac{H_0}{2}+K\right],\\
X'={}&-\frac{\ell}{r}X+(\varepsilon+p)e^{\nu/2}
\bigg[\frac12\left(\frac1r-\frac{\nu'}2\right)H_0
+\frac12\left(r\omega^2e^{-\nu}+\frac{\ell(\ell+1)}{2r}\right)H_1\\
&\hspace{12mm}+\frac12\left(\frac{3\nu'}2-\frac1r\right)K
-\frac{\ell(\ell+1)\nu'}{2r^2}V\\
&\hspace{12mm}-\frac1r\left(4\pi(\varepsilon+p)e^{\lambda/2}
+\omega^2e^{\lambda/2-\nu}
-\frac{r^2}{2}\frac{d}{dr}\frac{e^{-\lambda/2}\nu'}{r^2}\right)W\bigg].
\end{aligned}
\end{equation}

We write
\begin{equation}
\label{eq:complex_eigenfrequency}
\omega=\omega_R+i\omega_I,
\end{equation}
with the adopted time dependence,
\begin{equation}
e^{i\omega t}=e^{i\omega_Rt}e^{-\omega_It},
\end{equation}
and a stable damped mode has $\omega_I>0$. Regularity at the NS center restricts the four-dimensional solution space to two linearly
independent regular solutions. Following the power-series analysis of LD~\cite{detweiler.1985}, the leading coefficients satisfy
\begin{eqnarray}
H_1(0)&=&\frac{2\ell K(0)+16\pi(\varepsilon_{\rm center}+p_{\rm center})W(0)}
{\ell(\ell+1)},\\
X(0)&=&(\varepsilon_{\rm center}+p_{\rm center})e^{\nu_{\rm center}/2}
\left[\left(4\pi\left(\frac{\varepsilon_{\rm center}}{3}+p_{\rm center}\right)
-\frac{\omega^2e^{-\nu_{\rm center}}}{\ell}\right)W(0)
+\frac{K(0)}2\right],
\end{eqnarray}
where the subscript ``center'' denotes values at $r=0$ (not to be confused with the candidate density $x_c$ of equation~\eqref{eq:critico}).

At the free surface the Lagrangian pressure perturbation must vanish,
\begin{equation}
X(R)=0,
\end{equation}
and the surface condition, together with regularity at the NS center, constrains the admissible interior solutions. For a specified trial complex frequency $\omega$, two regular solutions are integrated outward from the center and three regular solutions inward from the surface. They are matched at an intermediate radius, primarily at $x=0.1$. The one-dimensional null space of the $4\times5$ connection matrix (when its rank is four) determines the interior solution up to an overall normalization. The discrete quasinormal frequencies are then identified by imposing the purely outgoing-wave condition on the exterior Zerilli solution.

The TOV and interior perturbation equations are integrated using $u=\ln(\varepsilon_{\rm center}/\varepsilon)$ and $\zeta=\sqrt{u}$, which regularize the center ($u\propto r^2$) and analytically eliminate the $1/c_s^2$ stiffness across the Hermite bridge and the crust tail, without requiring a sound-speed floor or EOS clipping. Details of state vectors, Jacobians, and surface cutoffs are provided in Appendix~\ref{app:normalization_fourier}.

In vacuum, the polar perturbation satisfies the Zerilli equation
\cite{zerilli.1970,lindblom.1983}. With
\begin{equation}
r_*=r+2M\ln\left(\frac{r}{2M}-1\right),
\end{equation}
it reads
\begin{equation}
\frac{d^2Z}{dr_*^2}+[\omega^2-V_Z(r)]Z=0,
\end{equation}
where
\begin{equation}
V_Z(r)=\left(1-\frac{2M}{r}\right)
\frac{2n^2(n+1)r^3+6n^2Mr^2+18nM^2r+18M^3}
{r^3(nr+3M)^2},
\end{equation}
and
\begin{equation}
n=\frac12(\ell-1)(\ell+2)=2\quad(\ell=2).
\end{equation}

The asymptotic decomposition is
\begin{equation}
Z\sim A_{\rm out}e^{-i\omega r_*}+A_{\rm in}e^{+i\omega r_*},
\label{eq:zerilli_asymptotics}
\end{equation}
and for the chosen temporal convention, the QNM outgoing-wave condition reads
\begin{equation}
A_{\rm in}(\omega)=0.
\end{equation}

Defining
\begin{equation}
P=\frac{dZ}{dr_*},
\end{equation}
the interior metric perturbations are related to the exterior Zerilli master function through the quadrupolar surface-matching relations of LD~\cite{lindblom.1983}, consistent with the gauge-invariant formulation of Moncrief~\cite{moncrief1974}
\begin{equation}
\begin{aligned}
Z(R) &=
\left.
\frac{r^3\left[(1-2M/r)H_1-K\right]}
{2+3M/r}
\right|_{R},\\[6pt]
P(R) &= -R^2K(R)-g(R)Z(R),\\[6pt]
g(r) &= \frac{6r^2+6Mr+6M^2}
{r^2(2r+3M)}.
\end{aligned}
\end{equation}

Here, $H_1$ and $K$ represent the metric perturbation amplitudes obtained from the interior solution of the LD system. These relations determine the normalization of $Z$ with respect to the interior solution, while the overall amplitude remains undetermined. The outgoing-wave condition is enforced using exterior complex scaling and verified through an independent real-axis asymptotic decomposition; consistency between these methods serves as numerical validation rather than independent physical confirmation.

At the surface, the spectral Wronskian is
\begin{equation}
\label{eq:qnm_wronskian}
\mathcal{W}(\omega)=Z_{\rm int}P_{\rm out}-P_{\rm int}Z_{\rm out},
\end{equation}
and the eigenvalue condition is
\begin{equation}
\label{eq:qnm_condition}
\mathcal{W}(\omega)=0.
\end{equation}

Where both Zerilli amplitudes are nonzero, the same condition can be expressed through the impedance residual
\begin{equation}
F=R\left(\frac{P_{\rm out}}{Z_{\rm out}}
-\frac{P_{\rm int}}{Z_{\rm int}}\right)
=\frac{R\mathcal{W}}{Z_{\rm int}Z_{\rm out}}.
\end{equation}

The Wronskian formulation differentiates genuine QNM zeros from poles that may occur in $F$ when $Z_{\rm int}=0$, whereas the impedance formulation offers a systematic local refinement of regular roots. The complex frequencies are determined by identifying simultaneous zeros of
the real and imaginary components of these equivalent spectral conditions. The radiative diagnostic
\begin{equation}
\label{eq:r_out}
\mathcal{R}_{\rm out}=\left|\frac{A_{\rm in}}{A_{\rm out}}\right|
\end{equation}
is obtained by decomposing the surface solution into its incoming and outgoing components and directly tests the radiative boundary condition. We also require stable frequencies under resolution and matching variations, a converged interior connection, and agreement between the two exterior constructions where applicable.

In physical units,
\begin{equation}
\label{eq:gw_frequency}
f_{\rm GW}=\frac{c\omega_R}{2\pi},\qquad
\frac{f_{\rm GW}}{\mathrm{kHz}}
=\frac{299\,792.458}{2\pi\,10^3}
\frac{\omega_R}{\mathrm{km}^{-1}},
\end{equation}
and
\begin{equation}
\label{eq:damping_time}
\tau_{\rm GW}=\frac{1}{c\omega_I},\qquad
\frac{\tau_{\rm GW}}{\mathrm{s}}
=\left(299\,792.458\frac{\omega_I}{\mathrm{km}^{-1}}\right)^{-1},
\end{equation}
where $c=299\,792.458\,\mathrm{km\,s^{-1}}$. Here, $\tau_{\rm GW}$ is the amplitude damping time associated solely with gravitational radiation in the cold, non-rotating, barotropic model. Viscosity, thermal and magnetic effects, superfluidity, nonequilibrium composition, and nonlinear dissipation are not included. The absence of composition gradients also excludes finite-frequency buoyancy $g$-modes.

The $f$ and $p$ modes are identified from the continuity of the acoustic branches together with the displacement, pressure, and metric eigenfunctions and their Cowling counterparts; frequency ordering or a single nodal count is not used in isolation \cite{kokkotas.1999}.

\section{Quadrupolar QNM spectra and transition layer}
\label{sec:QNM_results}

We compute the quadrupolar $f$ and first three $p$ modes for the two $1.4\,M_\odot$ backgrounds R1 ($R=13.41\,\mathrm{km}$, compactness $M/R\simeq 0.154$) and R2 ($R=11.69\,\mathrm{km}$, $M/R\simeq 0.177$). All eight eigenfrequencies satisfy the outgoing-wave condition $\mathcal{R}_{\rm out}<4\times10^{-9}$ (Table~\ref{tab:qnm-four-backgrounds}) and are reproduced across distinct internal integration schemes sharing the LD--Zerilli equations. Because the polytropic benchmark $p_1$ mode of Andersson, Kokkotas, and Schutz~\cite{andersson.1995} retains an unresolved $11.97\%$ difference in $\operatorname{Im}(M\omega)$ between the published value ($2.2\times 10^{-6}$) and our reproduced value ($2.4633\times 10^{-6}$), we classify our $p$-mode damping rates as internally verified rather than externally validated.

\begin{table}[!htbp]
\centering
\begin{minipage}{0.96\textwidth}
\centering
\footnotesize
\setlength{\tabcolsep}{2pt}
\renewcommand{\arraystretch}{1.35}
\begin{tabular*}{\linewidth}{
@{\extracolsep{\fill}}
cc
r
r
r
r
r
r
@{}
}
\toprule
NS & Mode
& $f_{\rm GW}$ (kHz)
& $\tau_{\rm GW}$ (s)
& $f_{\rm tr}^{\rm proxy}$
& $f_{\rm core}$
& $f_{\rm crust}$
& $\mathcal{R}_{\rm out}$ \\
\midrule
\multirow{4}{*}{R1}
& $f$   & $1.3964$  & $0.3709$              & $0.7107$ & $0.0142$ & $0.2751$ & $5.9\times10^{-10}$ \\
& $p_1$ & $6.2236$  & $165.0$               & $0.0155$ & $0.0012$ & $0.9833$ & $3.6\times10^{-12}$ \\
& $p_2$ & $10.9324$ & $7566$                & $0.0403$ & $0.0024$ & $0.9574$ & $8.1\times10^{-11}$ \\
& $p_3$ & $14.0779$ & $1.044\times10^{4}$   & $0.5122$ & $0.0241$ & $0.4637$ & $1.9\times10^{-11}$ \\
\midrule
\multirow{4}{*}{R2}
& $f$   & $1.6644$  & $0.2575$              & $0.6074$ & $0.2763$ & $0.1164$ & $3.5\times10^{-9}$ \\
& $p_1$ & $7.1621$  & $19.39$               & $0.6830$ & $0.0430$ & $0.2740$ & $2.4\times10^{-12}$ \\
& $p_2$ & $10.3218$ & $5.133\times10^{4}$   & $0.4526$ & $0.3822$ & $0.1652$ & $6.9\times10^{-11}$ \\
& $p_3$ & $15.0611$ & $2.086\times10^{4}$   & $0.4040$ & $0.5421$ & $0.0539$ & $6.5\times10^{-11}$ \\
\bottomrule
\end{tabular*}
\vspace{5pt}
\caption{
Quadrupolar mode frequencies, gravitational damping times, radial localization fractions in the transition layer [$f_{\rm tr}^{\rm proxy}$, equation~\eqref{eq:proxy}], core ($[0,r_+]$), and crust ($[r_-,R]$), which sum to unity, and outgoing-wave residuals [equation~\eqref{eq:r_out}] for R1 and R2. Internal numerical envelopes for fixed backgrounds are below $2\times10^{-7}$~kHz for $f_{\rm GW}$ and $0.11\%$ for $\tau_{\rm GW}$ (largest for R1 $p_3$); they exclude physical-model uncertainties, the family dispersion of Table~\ref{tab:regime_statistics}, and unresolved systematics. The residuals of R1 $p_3$ and R2 $p_2$, $p_3$ use extended-precision radiative reconstruction.
}
\label{tab:qnm-four-backgrounds}
\end{minipage}
\end{table}

In both NSs, frequencies follow $f_f<f_{p_1}<f_{p_2}<f_{p_3}$, yet switching to the more compact R2 configuration does not shift every mode upward: $f$, $p_1$, and $p_3$ increase by $0.268$, $0.938$, and $0.983\,\mathrm{kHz}$, respectively, whereas $p_2$ \emph{decreases} by $0.611\,\mathrm{kHz}$ ($10.9324 \to 10.3218\,\mathrm{kHz}$). Adjacent $p$-mode frequency spacings reflect this inversion, changing from $(4.709, 3.145)\,\mathrm{kHz}$ in R1 to $(3.160, 4.739)\,\mathrm{kHz}$ in R2. Two checks exclude simple explanations of this $p_2$ inversion: it persists in the Cowling approximation (see below), so it is not caused by metric coupling, and neither background crosses a candidate critical point (Sec.~\ref{sec:EOS}). It is, however, sensitive to the matching prescription. Appendix~\ref{app:matching} shows that admissible shifts of the matching endpoints change the low-order $p$-mode frequencies by up to $\sim10$--$12\%$ and can reverse the sign of the $p_2$ difference between R1 and R2. The inversion should therefore be regarded as a property of the adopted construction rather than a robust signature of the two regimes.

Gravitational damping times separate mode families: $\tau_{\rm GW}\simeq 0.26\text{--}0.37\,\mathrm{s}$ for $f$ modes, $19.4\text{--}165\,\mathrm{s}$ for $p_1$, and $7.6\times 10^3\text{--}5.1\times 10^4\,\mathrm{s}$ for $p_2$ and $p_3$. Within a single star, damping exhibits non-monotonic frequency dependence; for example, in R2, $p_3$ damps more rapidly than $p_2$ despite its higher oscillation frequency.

To quantify how strongly each eigenfunction samples the core--crust matching layer ($r_+<r_-$, labeling the high- and low-density boundaries), we introduce the normalized radial overlap proxy
\begin{equation}
\label{eq:proxy}
f_{\rm tr}^{\rm proxy}
=
\frac{\displaystyle\int_{r_+}^{r_-}(\varepsilon+p)e^{\lambda/2}|\xi_r^{\rm rad}(r)|^2r^2\,dr}
     {\displaystyle\int_0^R(\varepsilon+p)e^{\lambda/2}|\xi_r^{\rm rad}(r)|^2r^2\,dr},
\qquad
\xi_r^{\rm rad}(r)\equiv e^{\lambda/2}rW(r)\quad(\ell=2).
\end{equation}

Because equation~\eqref{eq:proxy} neglects tangential displacements and metric perturbations and weights by $|\xi_r^{\rm rad}|^2=e^\lambda|rW|^2$ (carrying an extra factor $e^\lambda$ relative to the orthonormal radial norm $g_{rr}|\xi^r|^2\propto |rW|^2$ of Sec.~\ref{sec:GW_Zerilli_amplitude}), it serves as a radial-localization diagnostic rather than a fraction of relativistic mode energy~\cite{friedman1978}. Notably, $p_1$ increases from $f_{\rm tr}^{\rm proxy}=0.0155$ in R1 ($>98\%$ in the crust) to $0.6830$ in R2, and $p_2$ increases from $0.0403$ to $0.4526$, while $f$ and $p_3$ exhibit greater transition overlaps in R1.

Finally, comparing full-GR frequencies against the relativistic Cowling approximation ($\delta g_{\mu\nu}=0$~\cite{cowling1941,kokkotas.1999}) via
\begin{equation}
\label{eq:cowling_error}
\delta_{\rm C}(\%) = 100\frac{|f_{\rm Cowling}-f_{\rm GR}|}{f_{\rm GR}}
\end{equation}
yields $(34.44, 2.81, 1.25, 2.64)\%$ in R1 and $(30.13, 7.13, 4.30, 2.42)\%$ in R2 for $(f,p_1,p_2,p_3)$, confirming stronger metric coupling for $f$ modes; the Cowling $p_2$ frequencies, $11.069$~kHz (R1) and $10.765$~kHz (R2), preserve the inversion for the adopted matching prescription.

\section{Normalized gravitational-wave response}
\label{sec:GW_Zerilli_amplitude}

Because the linear perturbation equations leave overall amplitudes arbitrary, comparing the GW emission of R1 and R2 requires a common displacement normalization. In the Martel--Poisson Zerilli--Moncrief convention~\cite{moncrief1974,martel2005}, the far-zone radiation field expands in spin-weighted spherical harmonics ${}_{-2}Y_{\ell m}(\theta,\phi)$ as 
\begin{equation} 
h_+-ih_\times=D^{-1}\sum_{\ell,m}\mathcal{N}_\ell Z_{\ell m}(t)\,{}_{-2}Y_{\ell m}(\theta,\phi),
\end{equation}
where 
\begin{equation} 
\mathcal{N}_\ell=\frac{1}{2}\sqrt{\frac{(\ell+2)!}{(\ell-2)!}}
\end{equation}
arises from rewriting the tensorial spherical harmonics $Y^{\ell m}_{AB}$ in the spin-weight $-2$ basis~\cite{martel2005}. Focusing on the dominant quadrupolar multipole $(\ell,m)=(2,2)$---where $A^{\rm out}_{22}$ denotes the $(\ell,m)=(2,2)$ outgoing Zerilli amplitude $A_{\rm out}$ of equation~\eqref{eq:zerilli_asymptotics}---at distance $D$, the harmonic-coefficient waveform (before multiplying by ${}_{-2}Y_{22}$) is
\begin{equation}
\mathfrak{h}_{22}(t)
\simeq \frac{\mathcal{N}_2}{D}A^{\rm out}_{22}\,e^{i\omega t},
\qquad
\mathcal{N}_2 = \frac{1}{2}\sqrt{\frac{(\ell+2)!}{(\ell-2)!}}\bigg|_{\ell=2}=\sqrt{6}.
\label{eq:zerilli_strain_relation}
\end{equation}

Taking the real part yields the reference harmonic~\cite{berti2009}
\begin{align}
h_{22}(t) &\simeq h_0 e^{-t/\tau_{\rm GW}}\cos(2\pi f_{\rm GW}t+\phi_0),
\qquad t\ge 0,
\label{eq:h22_ringdown}\\
h_0 &= \frac{\sqrt{6}}{D}\left|A^{\rm out}_{22}\right|,
\label{eq:h0_Aout}
\end{align}
where $t=t_{\rm obs}-r_*/c$ is retarded time and physical sky-projected strain requires both the $(\ell,\pm m)$ pair and ${}_{-2}Y_{2,\pm 2}(\theta,\phi)$. To remove the arbitrary eigenfunction scale cleanly, we normalize each mode by its maximum covariant radial displacement fraction in units of stellar radius $R$
\begin{equation}
\mathcal{D}
= \frac{1}{R}\max_{0\le r\le R}\left|e^{\lambda/2}\Xi^r(r)\right|
\overset{\mathrm{RW}}{=} \frac{1}{R}\max_{0\le r\le R}|rW(r)|,
\qquad
\overline{A}^{\rm out}_{22} = \frac{A^{\rm out}_{22}}{\mathcal{D}},
\label{eq:radial_displacement_normalization}
\end{equation}
where $\Xi^b=\xi^b+\mathfrak{p}^b$ is the gauge-invariant displacement of Appendix~\ref{app:normalization_fourier}, which reduces to $\xi^r$ in Regge--Wheeler gauge ($j_b=G=0$). Specifying a linear-regime peak radial displacement fraction $a=\mathcal{D}$ gives $h_0=\sqrt{6}\,(a/D)|\overline{A}^{\rm out}_{22}|$, or equivalently the normalized radiative amplitude
\begin{equation}
\mathcal{B} \equiv \frac{D}{a}h_0 = \sqrt{6}\left|\overline{A}^{\rm out}_{22}\right|,
\label{eq:normalized_radiative_amplitude}
\end{equation}
which has units of length ($\mathrm{km}$). Note that comparisons at fixed $a$ fix peak fractional displacement rather than total mode energy.

In the frequency domain (Appendix~\ref{app:normalization_fourier}, $\phi_0=0$, $f_0\equiv f_{\rm GW}$), we define $h_c(f)=2f|\tilde{h}(f)|$ and form the length-dimensioned normalized characteristic strain $\mathcal{S}_c(f)\equiv (D/a)h_c(f)$. Near a weakly damped resonance ($f_0\tau_{\rm GW}\gg 1$), this reduces to a Lorentzian profile with half-power Lorentzian width $\Delta f_{\rm FWHM}$ and peak height $\mathcal{S}_c(f_0)$:
\begin{align}
\mathcal{S}_c(f)&\simeq\frac{\mathcal{B}f}{\sqrt{\tau_{\rm GW}^{-2}+4\pi^2(f-f_0)^2}},
\qquad
\mathcal{S}_c(f_0)\simeq\mathcal{B}f_0\tau_{\rm GW}=\frac{\mathcal{B}Q_{\rm GW}}{\pi},
\label{eq:spectral_peak_quality_factor}\\
Q_{\rm GW}&=\pi f_0\tau_{\rm GW}=\frac{\operatorname{Re}(\omega)}{2\operatorname{Im}(\omega)},
\label{eq:gw_quality_factor}\\
\Delta f_{\rm FWHM}&\simeq\frac{1}{\pi\tau_{\rm GW}}=\frac{f_0}{Q_{\rm GW}},
\label{eq:gw_spectral_width}
\end{align}
evaluated with both positive- and negative-frequency poles in the numerical curves.

\begin{figure}[!htbp]
    \centering
    \includegraphics[width=\textwidth]{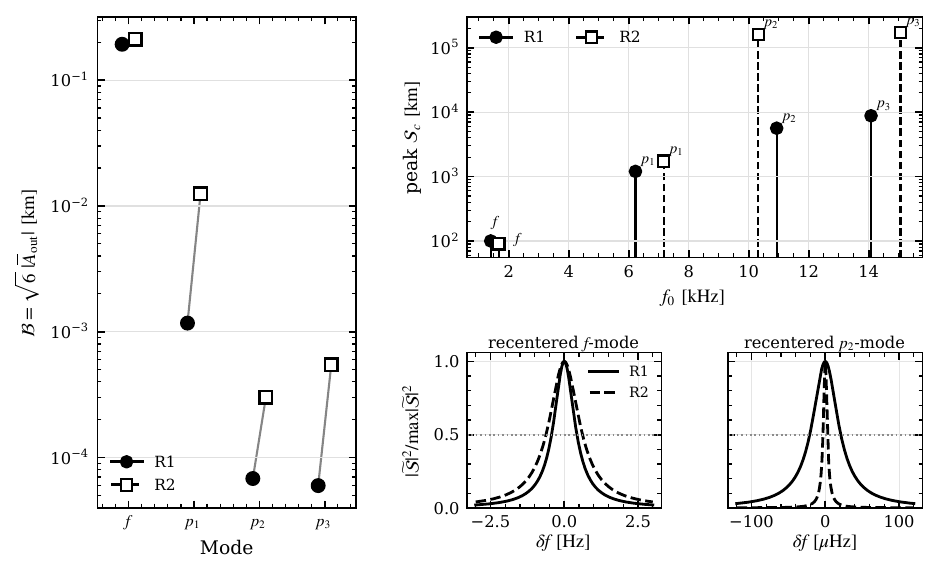}
    \caption{Normalized quadrupolar GW response of R1 and R2 at fixed peak radial displacement. Left: radiative amplitude $\mathcal{B}$ (km). Top right: infinite-duration spectral peaks $\mathcal{S}_c(f_0)$. Bottom: profiles $\mathcal{S}_c(f)$ around $f_0$ for the $f$ and $p_2$ modes.}
    \label{fig:normalized_radiative_response}
\end{figure}

Figure~\ref{fig:normalized_radiative_response} reveals an instructive inversion between time-domain amplitudes and infinite-duration spectral peaks. In the time domain, $f$ modes radiate most strongly by one to four orders of magnitude, and R2 exceeds R1 in all four families ($\mathcal{B}_{\rm R2}/\mathcal{B}_{\rm R1}=1.095, 10.67, 4.44, 9.14$ for $f, p_1, p_2, p_3$). Notice that these ratios do not correlate monotonically with $f_{\rm tr}^{\rm proxy}$: $p_1$ increases in both proxy and $\mathcal{B}$, whereas $p_3$ decreases in proxy yet grows $9.14\times$ in $\mathcal{B}$.

As a robustness check on the choice of mode normalization, replacing the peak-displacement norm $\mathcal{D}$ by an energy-weighted integral norm $\mathcal{D}_{\rm int}=[R^{-3}\int_0^R(\varepsilon+p)e^{\lambda/2}|\xi_r^{\rm rad}|^2 r^2 dr]^{1/2}$ leaves $f$-mode time-domain dominance intact (R2/R1 amplitude ratios $0.964, 2.860, 0.393, 0.612$) while reversing the R2 spectral ordering to $p_2>p_3>p_1>f$.

In the infinite-duration spectrum, however, the long gravitational lifetimes of the $p$ modes ($\mathcal{S}_c\propto Q_{\rm GW}$) reverse the hierarchy: $\mathcal{S}_c(f_0)$ climbs from $1.00\times 10^2\,\mathrm{km}$ ($f$) to $8.78\times 10^3\,\mathrm{km}$ ($p_3$) in R1, and from $90.5\,\mathrm{km}$ ($f$) to $1.72\times 10^5\,\mathrm{km}$ ($p_3$) in R2 (where R2 $p_2, p_3$ exceed R1 by $28.4\times$ and $19.5\times$, while $\Delta f_{\rm FWHM}$ narrows from $42.07$ to $6.20\,\mu\mathrm{Hz}$ for $p_2$ and widens from $0.858$ to $1.236\,\mathrm{Hz}$ for $f$).

Restricting the ringdown to a finite signal duration $0\le t\le T$ (Appendix~\ref{app:normalization_fourier}) gives, for $f_0^{-1}\ll T$, $\mathcal{S}_{c,T}(f_0)\simeq\mathcal{B}f_0\tau_{\rm GW}(1-e^{-T/\tau_{\rm GW}})$, so that $p$-mode dominance requires durations comparable to their damping times:
\begin{equation}
\mathcal{S}_{c,T}(f_0)
\simeq
\begin{cases}
\mathcal{B}f_0 T, & f_0^{-1}\ll T\ll\tau_{\rm GW},\\[4pt]
\mathcal{B}f_0\tau_{\rm GW}, & T\gg\tau_{\rm GW}.
\end{cases}
\label{eq:finite_duration_asymptotic_regimes}
\end{equation}

\begin{figure}[!htbp]
\centering
\includegraphics[width=\textwidth]{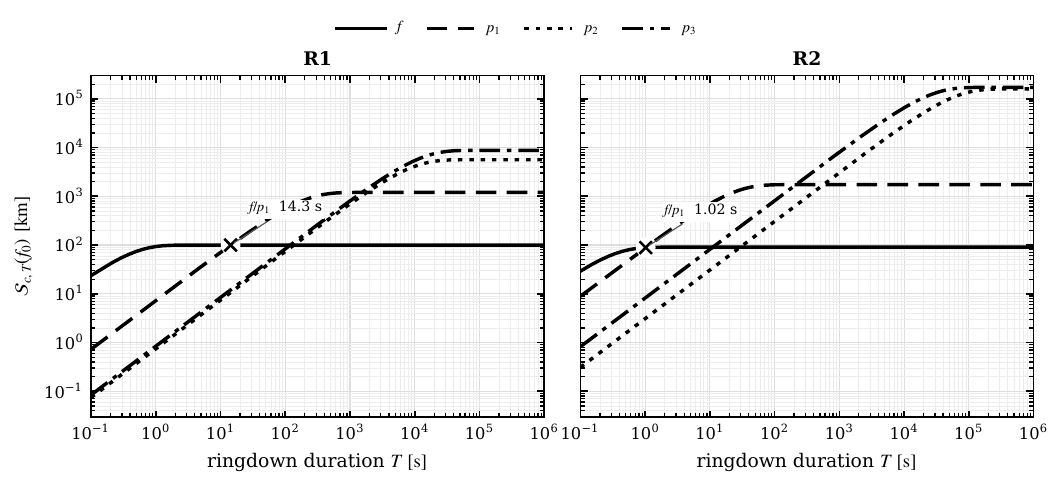}
\caption{Finite-duration spectral peak $\mathcal{S}_{c,T}(f_0)$ versus duration $T$ for R1 (left) and R2 (right), from equation~\eqref{eq:finite_duration_fourier}, for $f$ (solid), $p_1$ (dashed), $p_2$ (dotted), and $p_3$ (dash-dotted). Crosses mark the durations at which $p_1$ overtakes $f$.}
    \label{fig:finite_duration_radiative_response}
\end{figure}

As shown in Fig.~\ref{fig:finite_duration_radiative_response}, fundamental modes saturate within $\sim 1\,\mathrm{s}$, whereas $p_1$ overtakes $f$ only after $T\simeq 14.32\,\mathrm{s}$ (R1) or $1.019\,\mathrm{s}$ (R2), and $p_2$ reaches only $1.31\%$ (R1) and $0.195\%$ (R2) of its asymptotic peak at $T=100\,\mathrm{s}$ ($73.3\%$ vs.\ $17.7\%$ at $T=10^4\,\mathrm{s}$). Consequently, short astrophysical bursts preserve $f$-mode spectral dominance. Because excitation mechanisms, mode energies, distance, and detector noise curves are not determined here, $\mathcal{B}$ and $\mathcal{S}_c$ serve as normalized structural diagnostics rather than absolute strain or signal-to-noise ratio predictions (for the narrowest modes R1 $p_3$ and R2 $p_2, p_3$, frequency-resolution diagnostics are recorded in Appendix~\ref{app:normalization_fourier}). The $p$-mode damping times entering $\mathcal{S}_c$ and $\mathcal{S}_{c,T}$ depend strongly on how the eigenfunctions sample the matching layer; while Appendix~\ref{app:matching} quantifies only Cowling frequency and proxy shifts, the large proxy variations imply that full-GR $p$-mode $\tau_{\rm GW}$ values can vary substantially more than the $\sim10$--$12\%$ frequency shifts, and no external benchmark of $\tau_{\rm GW}$ for $p_2$ and $p_3$ is available for this class of EOS.

\section{Sensitivity to an additional phenomenological damping channel}
\label{sec:EM}

To test whether the spectral predominance of long-lived $p$ modes survives competing dissipation (such as magnetic or crustal coupling~\cite{leung.2022,burnaz.2025,gabler.2012,yakovlev.2024}), we add a deterministic amplitude damping channel weighted by the transition-layer proxy $f_{\rm tr}\equiv f_{\rm tr}^{\rm proxy}\in[0,1]$:
\begin{equation}
\tau_B^{-1} = C_B\left(\frac{B}{B_0}\right)^2 f_{\rm tr},
\qquad B_0 = 10^{15}\,\mathrm{G},
\label{eq:tauB_def}
\end{equation}
where $C_B$ (in $\mathrm{s}^{-1}$) parameterizes an uncalibrated coupling strength (we hold $f_0$, eigenfunctions, and $\mathcal{B}$ fixed, without solving MHD equations or conservative magnetic/elastic shifts~\cite{arrudacampos2026}). Matching $\tau_B^{-1}=\tau_{\rm GW}^{-1}$ for the $f$ mode at $B=B_0$ gives $C_{B,\rm eq}=1/(\tau_{\rm GW}f_{\rm tr})=3.794\,\mathrm{s}^{-1}$ (R1) and $6.395\,\mathrm{s}^{-1}$ (R2); we adopt $C_B=5\,\mathrm{s}^{-1}$ as a fiducial benchmark.

Combining both decay channels,
\begin{align}
\frac{1}{\tau_{\rm tot}} &= \frac{1}{\tau_{\rm GW}} + \frac{1}{\tau_B},
\qquad
\chi_B \equiv \frac{\tau_B^{-1}}{\tau_{\rm GW}^{-1}} = C_B\tau_{\rm GW}f_{\rm tr}\left(\frac{B}{B_0}\right)^2,
\label{eq:tau_total} \\
B_{\rm eq} &= \frac{B_0}{\sqrt{C_B\tau_{\rm GW}f_{\rm tr}}},
\label{eq:magnetic_equality_field}
\end{align}
which suppresses total damping time, quality factor ($Q_{\rm tot}=\pi f_{\rm GW}\tau_{\rm tot}$), and---in the weak-damping limit---spectral peak height identically:
\begin{equation}
\frac{\tau_{\rm tot}}{\tau_{\rm GW}}
= \frac{Q_{\rm tot}}{Q_{\rm GW}}
\simeq \frac{\mathcal{S}_{c,\rm tot}(f_0)}{\mathcal{S}_c(f_0)}
= \frac{1}{1+\chi_B}
= \frac{1}{1+(B/B_{\rm eq})^2}.
\label{eq:magnetic_damping_suppression}
\end{equation}

Appendix~\ref{app:two_channel_algebra} gives the full two-pole spectral expression~\eqref{eq:magnetic_spectral_peak_exact} used in the figures and the channel energy-partition formulas.

\begin{figure}[!htbp]
    \centering
    \includegraphics[width=\textwidth]{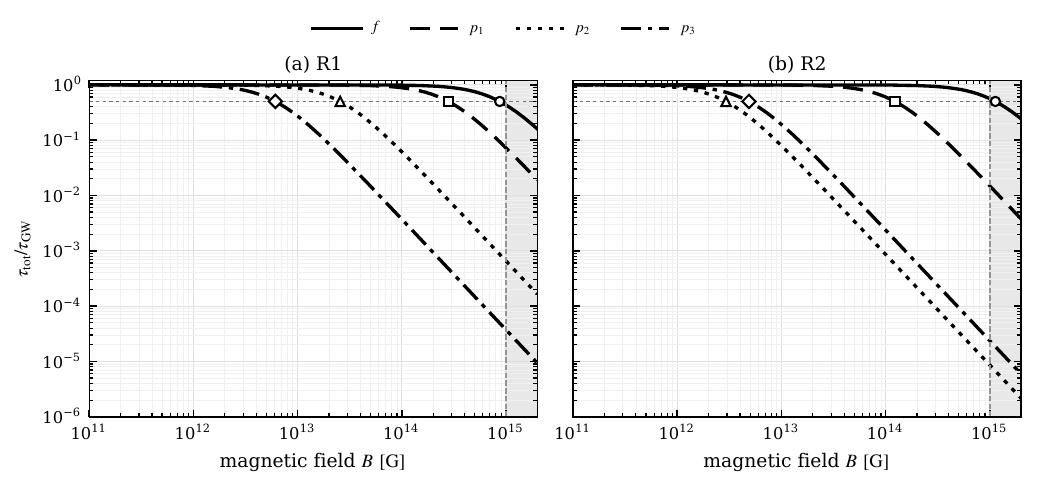}
    \caption{Suppression factor $\tau_{\rm tot}/\tau_{\rm GW}=Q_{\rm tot}/Q_{\rm GW}=1/(1+\chi_B)$ of lifetime and quality factor versus magnetic-field scale $B$ (in $\mathrm{G}$) at fiducial coupling $C_B=5\,\mathrm{s}^{-1}$ for R1 (a) and R2 (b). Markers identify each mode's equality field $B_{\rm eq}$ where $\tau_B=\tau_{\rm GW}$ ($\chi_B=1$); shaded bands above $10^{15}\,\mathrm{G}$ denote formal extrapolation beyond the nominal magnetar field scale.}
    \label{fig:magnetic_damping_competition}
\end{figure}

\begin{figure}[!htbp]
\centering
\includegraphics[width=\textwidth]{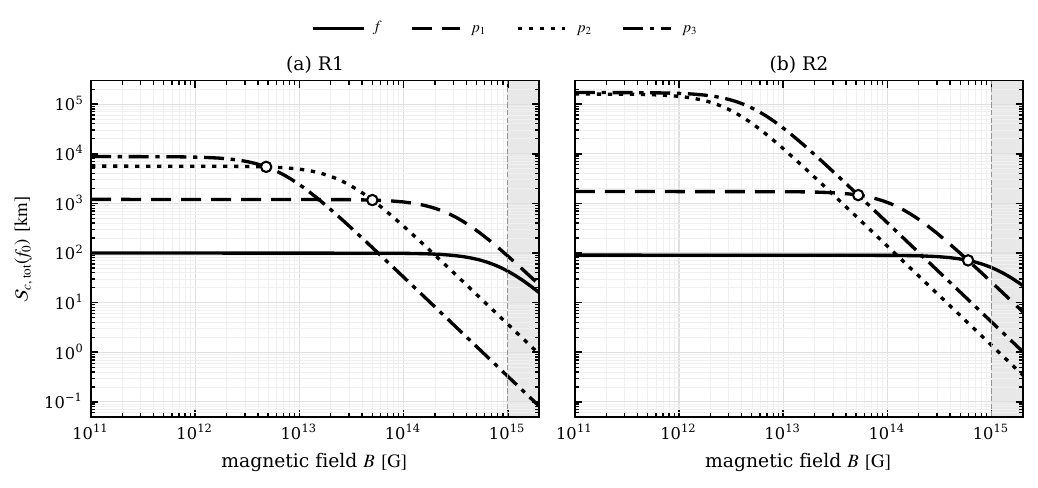}
\caption{Normalized two-channel characteristic strain peak $\mathcal{S}_{c,\rm tot}(f_0)$ (in $\mathrm{km}$) versus $B$ at $C_B=5\,\mathrm{s}^{-1}$ computed from equation~\eqref{eq:magnetic_spectral_peak_exact} for R1 (a) and R2 (b). Increasing $B$ quenches long-lived high overtones first; open circles mark changes of the dominant mode [equation~\eqref{eq:magnetic_spectral_hierarchy}].}
    \label{fig:magnetic_spectral_suppression}
\end{figure}

Figure~\ref{fig:magnetic_damping_competition} illustrates how strongly gravitational lifetimes separate the equality fields: $f$ modes cross at $B_{\rm eq}=8.71\times 10^{14}\,\mathrm{G}$ (R1) and $1.13\times 10^{15}\,\mathrm{G}$ (R2), whereas $p_2, p_3$ cross already at $10^{12}\text{--}10^{13}\,\mathrm{G}$ because even small $f_{\rm tr}$ values outweigh tiny gravitational rates $\tau_{\rm GW}^{-1}$. Consequently, increasing $B$ rapidly suppresses the $p$-mode peaks and reorders the dominant spectral mode (Fig.~\ref{fig:magnetic_spectral_suppression}):
\begin{equation}
\begin{aligned}
\mathrm{R1}:&\quad p_3 \xrightarrow{\,4.80\times 10^{12}\,\mathrm{G}\,} p_2 \xrightarrow{\,5.02\times 10^{13}\,\mathrm{G}\,} p_1,\\[4pt]
\mathrm{R2}:&\quad p_3 \xrightarrow{\,5.25\times 10^{13}\,\mathrm{G}\,} p_1 \xrightarrow{\,5.95\times 10^{14}\,\mathrm{G}\,} f.
\end{aligned}
\label{eq:magnetic_spectral_hierarchy}
\end{equation}

At $B=10^{15}\,\mathrm{G}$, R2's $p_2$ and $p_3$ peaks collapse by over four orders of magnitude ($1.60\times 10^5$ and $1.72\times 10^5\,\mathrm{km}$ down to $1.38$ and $4.07\,\mathrm{km}$), leaving the $f$ mode dominant ($50.8\,\mathrm{km}$). In R1, however, $p_1$'s low $f_{\rm tr}=0.0155$ shields it enough to retain $87.3\,\mathrm{km}$ ahead of $f$ ($43.1\,\mathrm{km}$, reflecting that equation~\eqref{eq:tauB_def} weights dissipation by $f_{\rm tr}$ rather than $f_{\rm crust}=0.9833$). When extra dissipation dominates ($\chi_B\gg 1$), the hierarchy shifts from $\tau_{\rm GW}$ to $\mathcal{B}f_0/(C_B f_{\rm tr})$ (Appendix~\ref{app:two_channel_algebra}). Since $B_{\rm eq}$ and the dominance reordering depend on both $f_{\rm tr}$ and $\tau_{\rm GW}$, they are likewise sensitive to the matching-endpoint placement (Appendix~\ref{app:matching}).

\section{Equation-of-state signatures in GW and EM observables}
\label{sec:observables}

The equilibrium backgrounds R1 and R2, along with the phenomenological damping results, are mapped onto multimessenger observables: (i) static $\ell=2$ tidal deformabilities $\Lambda_{1.4}$ probed during binary inspiral, and (ii) conditional electromagnetic luminosity and energy budgets from Sec.~\ref{sec:EM}.

\subsection{Static quadrupolar tidal Love numbers and GW170817}
\label{subsec:tidal_deformability}

A static external quadrupolar tidal field induces a stellar mass quadrupole characterized by the Love number $k_2$ and dimensionless deformability $\Lambda$. In the Regge--Wheeler gauge, the static ($\omega=0$) electric-type quadrupolar metric perturbation $H(r)\equiv r^2 H_0(r)|_{\omega=0}$ is governed via $y(r)=rH'(r)/H(r)$ by the Riccati equation~\cite{Hinderer_2008}
\begin{equation}
r\frac{dy}{dr}+y^2+y\,F(r)+r^2Q(r)=0,
\label{eq:tidal_riccati}
\end{equation}
where the metric- and EOS-dependent coefficients $F(r)$ and $Q(r)$ read
\begin{align}
F(r) &= e^{\lambda}\left[1-4\pi r^2(\varepsilon-p)\right],
\label{eq:tidal_F} \\
Q(r) &= 4\pi e^{\lambda}\left[5\varepsilon+9p+\frac{\varepsilon+p}{c_s^2}\right] - \frac{6e^{\lambda}}{r^2} - (\nu')^2,
\label{eq:tidal_Q}
\end{align}
and regularity at the stellar center ($r\to 0$, where $e^{\lambda}\to 1$ and $\nu'=\mathcal{O}(r)$) fixes the quadratic central Taylor expansion
\begin{equation}
y(r) = 2 - \frac{4\pi}{7}\left[\frac{\varepsilon_{\rm center}}{3}+11p_{\rm center}+\frac{\varepsilon_{\rm center}+p_{\rm center}}{c_{s,\rm center}^2}\right]r^2 + \mathcal{O}(r^4).
\label{eq:tidal_center}
\end{equation}

Because $Q(r)$ contains $(\varepsilon+p)/c_s^2$, which becomes large in the Hermite bridge and along the crust tail (e.g., $c_s^2\simeq1.2\times10^{-43}$ at $x_{\rm surf}=10^{-12}$ in R2), we integrate in $\zeta=\sqrt{\ln(x_{\rm center}/x)}$ with the dimensionless variables of Sec.~\ref{sec:EOS} ($\varepsilon_0=1$). The Jacobian 
\begin{equation} 
\frac{dr}{du} = x c_s^2 r^2\left(1-\frac{2m}{r}\right)[(x+\hat p)(m+4\pi r^3\hat p)]^{-1}
\end{equation} 
cancels the $c_s^2$ denominator, yielding
\begin{equation}
\frac{dy}{d\zeta}
= 2\zeta\Bigg\{
-\frac{xr(1-2m/r)}{(x+\hat{p})(m+4\pi r^3\hat{p})}
\,c_s^2\!\left[y^2+yF+4\pi r^2 e^{\lambda}(5x+9\hat{p})
-6e^\lambda-r^2(\nu')^2\right]
-\frac{4\pi x r^3}{m+4\pi r^3\hat{p}}
\Bigg\}.
\label{eq:tidal_zeta}
\end{equation}

In the idealized crust limit $x\to 0$, $\varepsilon(R)=0$ so the surface density-jump correction vanishes; at our numerical cutoff $x_{\rm surf}=10^{-12}$, $p_{\rm surf}/\varepsilon_0\le 7.1\times 10^{-19}$ (with surface-jump correction $4\pi R^3\varepsilon_{\rm surf}/M\le 3\times 10^{-12}$). Matching to the exterior potential at $y_R=y(R)$ and compactness $C=M/R$ yields the Love number~\cite{Hinderer_2008} (with the 2009 Erratum unit coefficient on $C(3y_R-2)$ ensuring exact $\mathcal{O}(C^4)$ cancellation \cite{Hinderer_erratum_2009}) and dimensionless deformability $\Lambda=\frac{2}{3}k_2 C^{-5}$:
\begin{align}
k_2(C,y_R) &= \frac{8C^5}{5}(1-2C)^2\left[2-y_R+2C(y_R-1)\right]
\Big\{2C\left[6-3y_R+3C(5y_R-8)\right] \nonumber \\
&\quad +4C^3\left[13-11y_R+C(3y_R-2)+2C^2(1+y_R)\right]
+3(1-2C)^2\left[2-y_R+2C(y_R-1)\right]\ln(1-2C)\Big\}^{-1}.
\label{eq:k2_def}
\end{align}

Before evaluating R1 and R2, the solver passed four verification checks: (i) $n=1$ Newtonian limit reproduced to relative error $6.7\times 10^{-5}$ at $C=10^{-5}$, benchmark $n=1$ energy polytropes~\cite{Hinderer_2008} within $1.0\%$, and $\gamma=2$ rest-mass polytropes for $C\in[0.05,0.20]$ within $0.055\%$; (ii) $C^2$ continuity residuals $<10^{-14}$ with $0<c_s^2\le 1$ and no floor; (iii) $\Lambda_{1.4}$ convergence $<2\times 10^{-8}$ across DOP853/Radau, $10\times$ tighter tolerances, halved $r_0$, and $x_{\rm surf}\in\{10^{-8},10^{-10},10^{-12}\}$ (and $<5\times 10^{-13}$ vs.\ 50-digit evaluation); and (iv) internal coordinate cross-agreement $<10^{-10}$ against direct-$u$ Radau integration.

\begin{table}[!htbp]
\centering
\small
\setlength{\tabcolsep}{5pt}
\begin{tabular}{lccccccc}
\hline\hline
Regime & $M/M_\odot$ & $R$ (km) & $C$ & $y_R$ & $k_2$ & $\Lambda_{1.4}$ & Inside GW170817 $90\%$ CI ($[70,580]$) \\
\hline
R1 & $1.40$ & $13.41$ & $0.15415$ & $-0.32380$ & $0.16821$ & $1288.41$ & No ($2.22\times$ upper edge) \\
R2 & $1.40$ & $11.69$ & $0.17690$ & $-0.45969$ & $0.15466$ & $595.14$  & No ($+2.6\%$ above upper edge) \\
\hline\hline
\end{tabular}
\caption{Static quadrupolar tidal observables of R1 and R2 at $M=1.4\,M_\odot$, evaluated to the surface cutoff $x_{\rm surf}=10^{-12}$ with $M_\odot=1.47667$~km, compared with the GW170817 low-spin $90\%$ credible interval $[70,580]$~\cite{abbott.2018b}. Derived quantities ($\Lambda_{1.4}$ and equation~\eqref{eq:lambda_decomp}) are evaluated from full-precision unrounded values.}
\label{tab:tidal_observables}
\end{table}

Table~\ref{tab:tidal_observables} shows that R1 and R2 separate by more than a factor of two in $\Lambda_{1.4}$:
\begin{equation}
\frac{\Lambda_{\rm R1}}{\Lambda_{\rm R2}}
= \left(\frac{k_{2,\rm R1}}{k_{2,\rm R2}}\right)\left(\frac{C_{\rm R2}}{C_{\rm R1}}\right)^5
= 1.08764 \times 1.99044 = 2.16488.
\label{eq:lambda_decomp}
\end{equation}

On a logarithmic scale, $89.1\%$ of $\ln(\Lambda_{\rm R1}/\Lambda_{\rm R2})$ is attributable to compactness, while $10.9\%$ is due to $k_2$. Alternative selections of $C$ (tail-corrected) and the solar-mass scale alter $\Lambda$ by less than $2\times10^{-4}$ in relative terms. Relative to the GW170817 low-spin bound (PhenomPNRT, common-EOS prior~\cite{abbott.2018b}), R1 exceeds the upper limit by a factor of $2.22$ and is therefore strongly disfavored, whereas R2 (whose high $k_2\simeq 0.155$ raises $\Lambda_{1.4}$ despite $R_{1.4}=11.69\,\mathrm{km}$) sits only $2.6\%$ above the bound, remaining within waveform-modeling, spin-prior, and EOS-parametrization uncertainties rather than being definitively excluded.

\subsection{Conditional electromagnetic energy and luminosity scales}
\label{subsec:em_energy_scales}

With the two-channel dissipation rates $P_B(t)=2E_{\rm mode}(t)/\tau_B$ and $P_{\rm GW}(t)=2E_{\rm mode}(t)/\tau_{\rm GW}$ of Sec.~\ref{sec:EM} and Appendix~\ref{app:two_channel_algebra}, an initial mode energy $E_0$ decays as $E_{\rm mode}(t)=E_0 e^{-t/t_{\rm energy}}$ with energy $e$-folding time $t_{\rm energy}=\tau_{\rm tot}/2$ and exact budget conservation $\int_0^\infty [P_{\rm GW}+P_B]\,dt=E_0$. Introducing a conditional radiative conversion efficiency $\eta_{\rm EM}\in(0,1]$ ($L_{\rm EM}(t)=\eta_{\rm EM} P_B(t)$) yields the peak luminosity and total electromagnetic energy output
\begin{equation}
L_{\rm EM}(0) = \frac{2\eta_{\rm EM} E_0}{\tau_B}
= 2\eta_{\rm EM} E_0 C_B \left(\frac{B}{B_0}\right)^2 f_{\rm tr},
\qquad
E_{\rm EM} = \eta_{\rm EM}\mathcal{F}_B E_0,
\label{eq:em_scales}
\end{equation}
where $\mathcal{F}_B=\tau_{\rm tot}/\tau_B=\chi_B/(1+\chi_B)$ [equation~\eqref{eq:tau_total}].

\begin{table}[!htbp]
\centering
\footnotesize
\setlength{\tabcolsep}{3.5pt}
\begin{tabular}{llccccccccc}
\hline\hline
NS & Mode & $\tau_{\rm GW}$ (s) & $f_{\rm tr}$ & $\tau_B$ (s) & $\tau_{\rm tot}$ (s) & $t_{\rm energy}$ (s) & $\mathcal{F}_B$ & $B_{\rm eq}$ (G) & $L_{\rm EM}(0)$ ($\mathrm{erg\,s^{-1}}$) & $E_{\rm EM}$ (erg) \\
\hline
R1 & $f$   & $0.3709$           & $0.7107$ & $0.2814$ & $0.1600$ & $0.0800$ & $0.5686$ & $8.711\times10^{14}$ & $7.107\times10^{45}$ & $5.686\times10^{44}$ \\
R1 & $p_1$ & $165.0$            & $0.0155$ & $12.92$  & $11.98$  & $5.990$  & $0.9274$ & $2.798\times10^{14}$ & $1.548\times10^{44}$ & $9.274\times10^{44}$ \\
R1 & $p_2$ & $7566$             & $0.0403$ & $4.968$  & $4.965$  & $2.482$  & $0.9993$ & $2.563\times10^{13}$ & $4.026\times10^{44}$ & $9.993\times10^{44}$ \\
R1 & $p_3$ & $1.044\times10^4$  & $0.5122$ & $0.3905$ & $0.3905$ & $0.1952$ & $1.0000$ & $6.117\times10^{12}$ & $5.122\times10^{45}$ & $1.000\times10^{45}$ \\
R2 & $f$   & $0.2575$           & $0.6074$ & $0.3293$ & $0.1445$ & $0.0722$ & $0.4388$ & $1.131\times10^{15}$ & $6.074\times10^{45}$ & $4.388\times10^{44}$ \\
R2 & $p_1$ & $19.39$            & $0.6830$ & $0.2928$ & $0.2885$ & $0.1442$ & $0.9851$ & $1.229\times10^{14}$ & $6.830\times10^{45}$ & $9.851\times10^{44}$ \\
R2 & $p_2$ & $5.133\times10^4$  & $0.4526$ & $0.4419$ & $0.4419$ & $0.2209$ & $1.0000$ & $2.934\times10^{12}$ & $4.526\times10^{45}$ & $1.000\times10^{45}$ \\
R2 & $p_3$ & $2.086\times10^4$  & $0.4040$ & $0.4951$ & $0.4950$ & $0.2475$ & $1.0000$ & $4.871\times10^{12}$ & $4.040\times10^{45}$ & $1.000\times10^{45}$ \\
\hline\hline
\end{tabular}
\caption{Conditional energy-budget scales of the eight modes at $B=10^{15}\,\mathrm{G}$, $C_B=5\,\mathrm{s}^{-1}$, $E_0=10^{46}\,\mathrm{erg}$, and $\eta_{\rm EM}=0.1$; $L_{\rm EM}(0)$ and $E_{\rm EM}$ scale linearly with $\eta_{\rm EM}$.}
\label{tab:em_budget_scales}
\end{table}

Table~\ref{tab:em_budget_scales} shows that EOS structure reverses the EM partition between mode families. For the $f$ mode, R1 channels a larger energy fraction ($E_{\rm EM}=5.69\times 10^{44}\,\mathrm{erg}$ vs.\ $4.39\times 10^{44}\,\mathrm{erg}$ in R2 at $\eta_{\rm EM}=0.1$), whereas for $p_1$, R2's $44\times$ larger transition overlap ($0.6830$ vs.\ $0.0155$) boosts initial luminosity by a factor of $\approx 44$ ($6.83\times 10^{45}$ vs.\ $1.55\times 10^{44}\,\mathrm{erg\,s^{-1}}$) and shortens decay from $t_{\rm energy}=5.99\,\mathrm{s}$ to $0.144\,\mathrm{s}$. Moreover, equations~\eqref{eq:tauB_def}, \eqref{eq:magnetic_equality_field}, and~\eqref{eq:em_scales} scale oppositely with the free coupling $C_B$:
\begin{equation}
B_{\rm eq} \propto C_B^{-1/2},
\qquad
L_{\rm EM}(0) \propto C_B^{+1} \quad (\text{fixed } B,\,E_0,\,\eta_{\rm EM}),
\label{eq:CB_opposite_scaling}
\end{equation}
while $E_{\rm EM}=L_{\rm EM}(0)\,t_{\rm energy}$ saturates nonlinearly toward $\eta_{\rm EM}E_0$ once $\tau_B\ll\tau_{\rm GW}$. Without solving relativistic MHD, magnetic field topology~\cite{leung.2022}, crustal failure ($\sim 10\,\mathrm{ms}$)~\cite{burnaz.2025}, Alfv\'en--shear coupling~\cite{gabler.2012,yakovlev.2024}, or radiation transport, these remain conditional energy scales rather than observable flux predictions.

\subsection{Scope note on post-merger spectral relations}
\label{subsec:postmerger_scope}

Although the canonical $1.6\,M_\odot$ radii $R_{1.6}=13.83\,\mathrm{km}$ (R1) and $11.90\,\mathrm{km}$ (R2)---commonly used in empirical post-merger fits---are readily obtained, we refrain from extrapolating these cold, non-rotating equilibrium stars to post-merger $f_2$ peak relations: Ref.~\cite{takami.2014} demonstrates quasi-universality only for the secondary peak $f_1$, with significant EOS scatter in $f_2$, and Ref.~\cite{soultanis.2022} varies total binary mass within a single EOS (MPA1). Robust quantitative post-merger $f_2$ predictions necessitate thermal, differentially rotating merger simulations.

\section{Discussion and conclusions}
\label{sec:conclusions}

We investigated how internal EOS stratification shapes both the quadrupolar QNM spectrum and multimessenger observables at a canonical mass of $M=1.4\,M_\odot$. Comparing the softer, larger-radius R1 model ($R=13.41\,\mathrm{km}$, broad transition layer $r_+/R\simeq 0.43$) with the more compact R2 model ($R=11.69\,\mathrm{km}$, $r_+/R\simeq 0.77$)---both supporting $M_{\max}\simeq 2\,M_\odot$---shows that maximum mass alone leaves internal structure, oscillation spectra, and tidal response strongly underdetermined.

Frequencies and damping times do not follow simple compactness scaling: for the adopted matching prescription, the $f$, $p_1$, and $p_3$ frequencies increase in R2 while $p_2$ decreases by $0.611\,\mathrm{kHz}$, and the $p_1$ overlap with the transition layer rises from $0.0155$ (R1) to $0.6830$ (R2). Within the matching layer, the narrow low-$c_s^2$ trough acts as an effective density jump near $r/R\simeq0.89$: the depth of the $c_s^2$ minimum is immaterial, whereas the placement of the matching endpoints shifts the low-order $p$-mode frequencies by up to $\sim10$--$12\%$ and can reverse the $p_2$ ordering between R1 and R2 (Appendix~\ref{app:matching}). At fixed peak displacement, $f$ modes have the largest radiative amplitudes, whereas the long-lived $p$ modes ($\tau_{\rm GW}\sim20$--$5\times10^4\,\mathrm{s}$) dominate the infinite-duration characteristic strain. Finite signal durations or the additional damping channel remove this high-overtone dominance: at $B=10^{15}\,\mathrm{G}$, the largest damped spectral peak belongs to $p_1$ in R1 and to $f$ in R2, while the initial conditional EM power peaks in $f$ for R1 and in $p_1$ for R2.

Static tides yield $\Lambda_{1.4}\simeq1288$ (R1) and $\simeq595$ (R2), with $89.1\%$ of the logarithmic separation determined by compactness; R1 is inconsistent with GW170817, while R2 exceeds its $90\%$ upper limit by $2.6\%$. In the conditional two-channel model ($E_0=10^{46}\,\mathrm{erg}$, $\eta_{\rm EM}=0.1$, $C_B=5\,\mathrm{s}^{-1}$, $B=10^{15}\,\mathrm{G}$, scaling linearly with $\eta_{\rm EM}$), the EOS structure alters the initial $p_1$ power by a factor of $\approx44$ between R1 and R2.

These conclusions apply to cold, non-rotating, barotropic fluid stars (omitting viscosity, superfluidity, crust elasticity, MHD coupling, and thermal/rotational merger support) and retain the unresolved $\sim 12\%$ external $p_1$-damping discrepancy~\cite{andersson.1995}. Without a physical criterion to determine the matching endpoints, their placement is a modeling uncertainty in the piecewise construction. Priority extensions include full-GR damping times for alternative matching prescriptions, a physically motivated choice of the matching densities, mass sequences for $p$ modes, joint Bayesian EOS inference with updated inspiral/NICER catalogs~\cite{hinderer.2016,chatziioannou.2020,abbott.2020b,riley.2019,miller.2019}, and full post-merger and ejecta simulations~\cite{sathyaprakash2009,takami.2014,baiotti.2019,soultanis.2022,bamber.2025,kasen.2017,metzger.2020,pang.2023}.

\section*{Acknowledgments}

SDC and PHFA acknowledge the Federal University of São Carlos and the Applied Mathematics Laboratory for their institutional support.

\appendix
\section{Numerical regularization, normalization, and Fourier reconstruction}
\label{app:normalization_fourier}

To integrate the interior TOV and LD equations smoothly near the origin and across the low-$c_s^2$ Hermite bridge without imposing an artificial sound-speed floor, the solver uses $u=\ln(\varepsilon_{\rm center}/\varepsilon)$ and $\zeta=\sqrt{u}$ (so $u\propto r^2$ near $r=0$), integrating the TOV background in $\hat r=r/L_0, \hat m=m/L_0$ ($L_0=70.62134\,\mathrm{km}$) and evolving the dimensionless LD state $(L^2 H_1, L^2 K, W, L^4 X)^{\mathsf T}$ with $L=R$. Combining the TOV derivative with $c_s^2=dp/d\varepsilon$ gives
\begin{equation}
\frac{dr}{d\zeta} = \frac{2\zeta\varepsilon c_s^2 r(r-2m)}{(\varepsilon+p)(m+4\pi r^3p)},
\qquad\Longrightarrow\qquad
\frac{1}{\Gamma_1 p}\frac{dr}{d\zeta} = \frac{2\zeta\varepsilon r(r-2m)}{(\varepsilon+p)^2(m+4\pi r^3p)},
\end{equation}
canceling the $1/c_s^2$ factor in $W'$ identically. For inward surface integrations in $u$, the regular state $(L^2 H_1, L^2 K, W, q)^{\mathsf T}$ uses
\begin{equation}
q=\frac{L^2 X}{(\varepsilon+p)e^{\nu/2}},
\label{eq:surface_pressure_variable}
\end{equation}
so $q\to 0$ cleanly as $c_s^2\propto x^{\gamma-1}\to 0$ ($\gamma=\min(\tau_2,\sigma_2)>1$), initialized from the asymptotic series at cutoff $x_{\rm cut}=10^{-48}$ (refined to $10^{-54}$ for $p$ modes) in R1 and $10^{-9}$ ($10^{-15}$) in R2.

Following Ref.~\cite{martel2005}, the displacement in Sec.~\ref{sec:GW_Zerilli_amplitude} extends gauge-invariantly via $\mathfrak{p}_b=j_b-\frac{r^2}{2}\nabla_b G$, so under a gauge vector $\eta^\mu$, $\xi^b\to\xi^b+\eta^b$ and $\mathfrak{p}^b\to\mathfrak{p}^b-\eta^b$ leave $\Xi^b=\xi^b+\mathfrak{p}^b$ invariant to first order. Rescaling eigenfunctions by $C\neq 0$ sends $A^{\rm out}_{22}\to C A^{\rm out}_{22}$ and $\mathcal{D}\to|C|\mathcal{D}$, making $|\overline{A}^{\rm out}_{22}|$ scale-independent.

With causal support $t\ge 0$, $\phi_0=0$, and $f_0\equiv f_{\rm GW}$, the Fourier transform 
\begin{equation} 
\tilde h(f)=\int_0^\infty h_{22}(t)e^{-2\pi i f t}\,dt
\end{equation}
yields
\begin{equation}
\tilde{h}(f)
= \frac{h_0}{2}
\left[\frac{1}{\tau_{\rm GW}^{-1}+2\pi i(f-f_0)}+\frac{1}{\tau_{\rm GW}^{-1}+2\pi i(f+f_0)}\right],
\label{eq:ringdown_fourier_transform}
\end{equation}
and restricting to $0\le t\le T$ gives
\begin{equation}
\tilde{h}_T(f)
= \frac{h_0}{2}
\left[\frac{1-e^{-z_-T}}{z_-}+\frac{1-e^{-z_+T}}{z_+}\right],
\qquad z_\mp=\tau_{\rm GW}^{-1}+2\pi i(f\mp f_0),
\label{eq:finite_duration_fourier}
\end{equation}
reproducing equation~\eqref{eq:ringdown_fourier_transform} as $T\to\infty$ (verified independently to $2.2\times 10^{-15}$ and Parseval's identity to $6.7\times 10^{-9}$). Defining $\mathcal{U}_f=\delta f_0/\Delta f_{\rm FWHM}$ from the numerical frequency envelope $\delta f_0$, the three narrowest resonances have $\mathcal{U}_f\simeq 5.85$ (R1 $p_3$, $\delta f_0\simeq 1.78\times 10^{-7}\,\mathrm{kHz}$), $13.61$ (R2 $p_2$, $8.44\times 10^{-8}\,\mathrm{kHz}$), and $11.37$ (R2 $p_3$, $1.74\times 10^{-7}\,\mathrm{kHz}$), while the remaining five modes satisfy $\mathcal{U}_f<1$.

\section{Algebra of the two-channel damping model}
\label{app:two_channel_algebra}

With amplitude damping times $\tau_{\rm GW}$ and $\tau_B$, energy loss obeys 
\begin{equation} 
\frac{dE_{\rm mode}}{dt} = -2(\tau_{\rm GW}^{-1}+\tau_B^{-1})E_{\rm mode},
\end{equation}
yielding 
\begin{equation} 
E_{\rm mode}(t)=E_0 e^{-2t/\tau_{\rm tot}}
\end{equation}
and individual channel energy fractions ($\chi_B=\tau_{\rm GW}/\tau_B$):
\begin{equation}
\mathcal{F}_{\rm GW} = \frac{1}{1+\chi_B},
\qquad
\mathcal{F}_B = \frac{\chi_B}{1+\chi_B},
\qquad
\mathcal{F}_{\rm GW}+\mathcal{F}_B=1.
\label{eq:GW_energy_fraction}
\end{equation}

Weak-damping linewidth broadening follows $\Delta f_{\rm tot}/\Delta f_{\rm GW}\simeq 1+\chi_B$, while for $B\gg B_{\rm eq}$, $\tau_{\rm tot}/\tau_{\rm GW}\simeq (B_{\rm eq}/B)^2$. At $B=10^{15}\,\mathrm{G}$ and $C_B=5\,\mathrm{s}^{-1}$, for instance, the R2 $p_2$ quality factor drops from $1.66\times10^9$ to $1.43\times10^4$ and its FWHM grows from $6.20\,\mu\mathrm{Hz}$ to $0.720\,\mathrm{Hz}$; $\tau_{\rm tot}$ and $B_{\rm eq}$ of all modes are listed in Table~\ref{tab:em_budget_scales}.

Replacing $\tau_{\rm GW}$ with $\tau_{\rm tot}$ in Sec.~\ref{sec:GW_Zerilli_amplitude} defines 
\begin{equation} 
\mathcal{S}_{\rm tot}(t)=\mathcal{B}e^{-t/\tau_{\rm tot}}\cos(2\pi f_0 t)
\end{equation} 
and normalized characteristic strain $\mathcal{S}_{c,\rm tot}(f)=2f|\widetilde{\mathcal{S}}_{\rm tot}(f)|$, whose exact peak (used in Fig.~\ref{fig:magnetic_spectral_suppression}) is
\begin{equation}
\mathcal{S}_{c,\rm tot}(f_0)
= \mathcal{B}f_0\left|\frac{1}{\tau_{\rm tot}^{-1}}+\frac{1}{\tau_{\rm tot}^{-1}+4\pi i f_0}\right|
\simeq \mathcal{B}f_0\tau_{\rm tot},
\label{eq:magnetic_spectral_peak_exact}
\end{equation}
agreeing with the weak-damping limit to $1.39\times 10^{-6}$ ($\max\,\tau_{\rm tot}^{-1}/(2\pi f_0)=1.93\times 10^{-3}$). When $\chi_B\gg 1$,
\begin{equation}
\mathcal{S}_{c,\rm tot}(f_0)\simeq \frac{\mathcal{B}f_0}{C_B f_{\rm tr}}\left(\frac{B_0}{B}\right)^2.
\label{eq:magnetic_dominated_spectral_limit}
\end{equation}

\section{Sensitivity to the matching prescription}
\label{app:matching}

The matching endpoints $(x_-,x_+)$ in Sec.~\ref{sec:TOV} are determined by a numerical criterion: minimizing $\Delta x_{\rm tr}$ subject to the constraint $c_s^2\ge\delta$, rather than by a physical requirement. Alternative admissible prescriptions remain consistent with the overall construction; therefore, we evaluate the dependence of the spectrum on this choice. Because the test involves numerous stellar backgrounds, we conduct it within the relativistic Cowling approximation, which yields frequencies and eigenfunctions but does not provide damping times.

\subsection{Reconstruction and validation}

We rebuilt R1 and R2 using the full-precision representative parameters---specifically $(\alpha_1,\beta_1,\tau_1,\sigma_1)=(0.0949948749163878, 0.505088994606049, 0.0590639650574303, -0.0184319169319672)$, $(\alpha_2,\beta_2,\tau_2,\sigma_2)=(0.0133458782951822, 0.0001378091107834, 1.98948364538545, 1.1908895831391113)$, and $x_{\rm center}=1.4096541261058633$ for R1; and $(0.0419227030827152, 0.0899217224040135, 0.1732622572911641, 1.65312507472201)$, $(0.0099909220368887, 0.0039261945365307, 17.07394796854158, 4.429108569344152)$, and $x_{\rm center}=2.4786322789029667$ for R2 (with $G=6.6743\times 10^{-8}\,\mathrm{cm^3\,g^{-1}\,s^{-2}}$ and $M_\odot=1.98847\times 10^{33}\,\mathrm{g}$)---together with the endpoints of Sec.~\ref{sec:TOV}, and integrated the TOV equations in the coordinate $\zeta=\sqrt{u}$ of Sec.~\ref{sec:oscillations}. At
$M=1.4\,M_\odot$ this gives $R=13.41$ and $11.69$~km and $x_{1.4}=1.41$ and $2.48$, and the layer minima $c^2_{s,\min}=9.90\times10^{-9}$ (R1) and $6.71\times10^{-9}$ (R2) of equation~\eqref{eq:cs2_min_R2}. Minimizing the matching width with
$\delta=10^{-9}$ recovers $x_+$ of R1 to within $4\times10^{-9}$; for R2 it returns endpoints shifted by $4\times10^{-4}$ with the same width to within $10^{-5}$, so the minimum-width solution is nearly degenerate along $x_-$. The positive minimum of R2 is not preserved by the rounded parameters of Table~\ref{tab:regime_statistics}, which give $c^2_{s,\min}\simeq-6\times10^{-4}$ with the same endpoints.

The quadrupolar modes were computed from the relativistic Cowling equations~\cite{prakash.2022}, written in terms of the rescaled amplitudes $\widetilde{W}(r)=r^{\ell+1}W(r)$ and $\widetilde{V}(r)=r^\ell V(r)$ [so that $\xi^r=e^{-\lambda/2}\widetilde{W}r^{-2}Y_{\ell m}e^{i\omega t}$ relative to Sec.~\ref{sec:oscillations}]:
\begin{equation}
\begin{aligned}
\widetilde{W}'&=\frac{d\varepsilon}{dp}\left[\omega^2r^2e^{\lambda/2-\nu}\widetilde{V}+\frac{\nu'}{2}\widetilde{W}\right]
-\ell(\ell+1)e^{\lambda/2}\widetilde{V},\\
\widetilde{V}'&=\nu'\widetilde{V}-e^{\lambda/2}\frac{\widetilde{W}}{r^2},
\end{aligned}
\label{eq:cowling_system}
\end{equation}
integrated in $\zeta$ with real $\omega=2\pi f_{\rm Cowling}$, in which the factor $d\varepsilon/dp=1/c_s^2$ is compensated by the Jacobian $dr/d\zeta\propto c_s^2$. The surface condition is that the bracket multiplying $d\varepsilon/dp$ vanishes, i.e., $\Delta p/(\varepsilon+p)=0$ (implying $\Delta p=0$ at $r=R$). The Cowling frequencies of the
reconstructed backgrounds reproduce the deviations $\delta_{\rm C}$ of Sec.~\ref{sec:QNM_results} to within $0.01$ percentage points for both
configurations, and the proxies $f_{\rm tr}^{\rm proxy}$ obtained from the Cowling eigenfunctions, $(0.667,0.018,0.030,0.473)$ for R1 and
$(0.633,0.678,0.454,0.403)$ for R2, reproduce the full-GR values of Table~\ref{tab:qnm-four-backgrounds} to within $0.05$ in absolute value. The frequencies are stable to better than $10^{-6}$ under doubling the radial grid and changing the surface cutoff.

\subsection{Alternative prescriptions}

\begin{figure}[!htbp]
\centering
\includegraphics[width=0.8\textwidth]{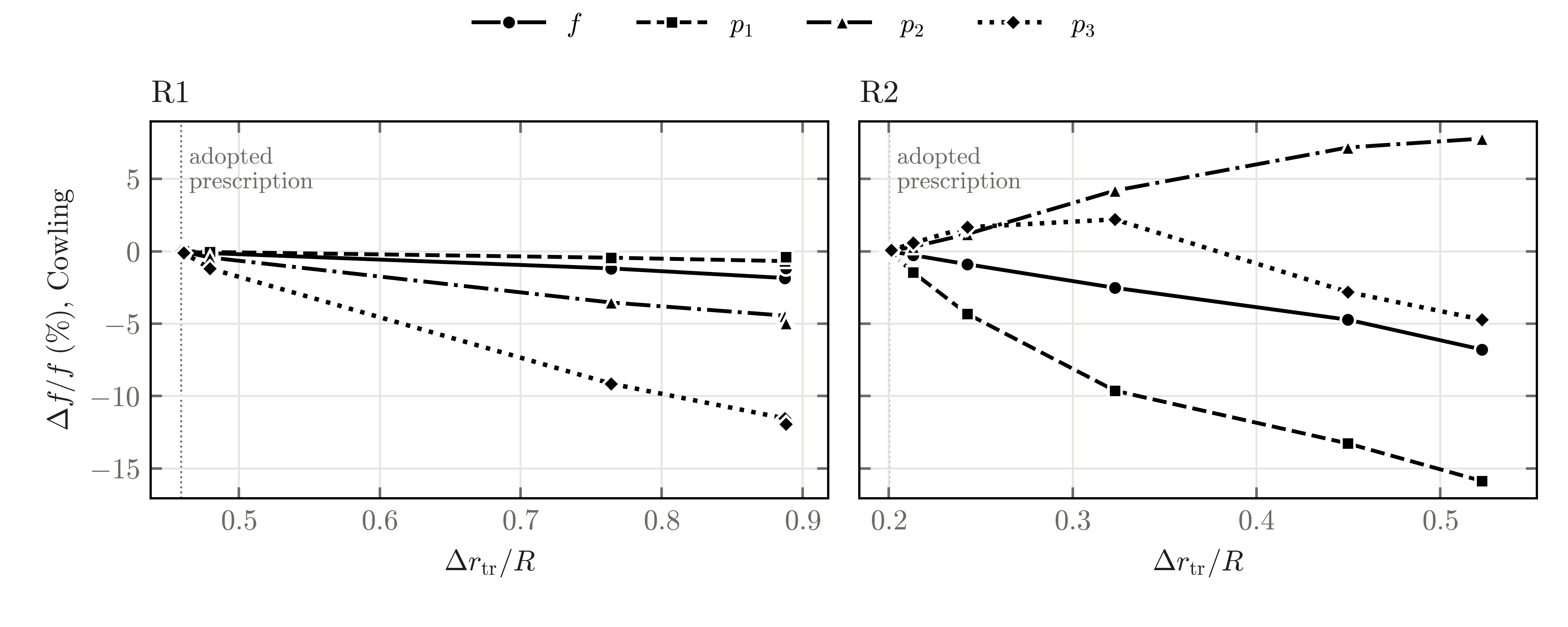}
\caption{Fractional shift in Cowling frequencies relative to the adopted prescription (A), plotted as a function of the radial thickness $\Delta r_{\rm tr}/R$ across the parameter scans of families (i) and (ii) for R1 and R2. The dotted line indicates the adopted prescription.}
\label{fig:matching_sensitivity}
\end{figure}

Two families of admissible prescriptions were considered, keeping the EOS parameters fixed: (i) larger positivity margins, $\delta=10^{-6}$--$10^{-1}$, with $x_-$ fixed at its adopted value and $x_+$ set to the smallest admissible value (for R2 at $\delta=10^{-1}$
no admissible $x_+$ exists at that $x_-$, and both endpoints were varied); and (ii) wider layers, obtained by shifting the adopted $x_+$
by $0.05$--$0.30$ at fixed $x_-$. Table~\ref{tab:matching_sensitivity} summarizes the representative prescriptions A--E, and Fig.~\ref{fig:matching_sensitivity} displays the full scans.

\begin{table}[!htbp]
\centering
\footnotesize
\setlength{\tabcolsep}{4pt}
\begin{tabular}{llccccccc}
\toprule
NS & Prescription & $c^2_{s,\min}$ & $R$ (km) & $\Delta r_{\rm tr}/R$
& $\Delta f_f/f_f$ & $\Delta f_{p_1}/f_{p_1}$ & $\Delta f_{p_2}/f_{p_2}$
& $\Delta f_{p_3}/f_{p_3}$ \\
\midrule
R1 & A: adopted        & $9.9\times10^{-9}$ & 13.411 & 0.458 & -- & -- & -- & -- \\
   & B: $\delta=10^{-3}$ & $1.0\times10^{-3}$ & 13.413 & 0.460 & $-0.01\%$ & $-0.01\%$ & $-0.04\%$ & $-0.11\%$ \\
   & C: $\delta=10^{-2}$ & $1.0\times10^{-2}$ & 13.424 & 0.478 & $-0.14\%$ & $-0.06\%$ & $-0.41\%$ & $-1.20\%$ \\
   & D: $x_++0.05$       & $2.7\times10^{-2}$ & 13.525 & 0.766 & $-1.20\%$ & $-0.44\%$ & $-3.33\%$ & $-9.31\%$ \\
   & E: $x_++0.15$       & $2.7\times10^{-2}$ & 13.589 & 0.885 & $-1.87\%$ & $-0.68\%$ & $-4.16\%$ & $-11.75\%$ \\
\midrule
R2 & A: adopted        & $6.7\times10^{-9}$ & 11.686 & 0.199 & -- & -- & -- & -- \\
   & B: $\delta=10^{-3}$ & $1.0\times10^{-3}$ & 11.689 & 0.201 & $-0.03\%$ & $-0.15\%$ & $+0.02\%$ & $+0.06\%$ \\
   & C: $\delta=10^{-2}$ & $1.0\times10^{-2}$ & 11.711 & 0.212 & $-0.28\%$ & $-1.48\%$ & $+0.27\%$ & $+0.56\%$ \\
   & D: $x_++0.05$       & $3.0\times10^{-2}$ & 11.765 & 0.241 & $-0.88\%$ & $-4.28\%$ & $+1.09\%$ & $+1.62\%$ \\
   & E: $x_++0.15$       & $7.2\times10^{-2}$ & 11.906 & 0.322 & $-2.52\%$ & $-9.72\%$ & $+4.06\%$ & $+2.28\%$ \\
\bottomrule
\end{tabular}
\caption{Sensitivity of the Cowling frequencies of the $1.4\,M_\odot$ configurations to the matching prescription. Prescription A uses the
endpoints of Sec.~\ref{sec:TOV}; B and C raise the positivity margin $\delta$ at fixed $x_-$; D and E widen the layer at fixed $x_-$. Frequency changes are relative to A.}
\label{tab:matching_sensitivity}
\end{table}

The two families yield distinct conclusions. Increasing the margin from $\delta\simeq10^{-8}$ to $10^{-3}$ eliminates the near-zero minimum of $c_s^2$ while maintaining the layer geometry; the frequencies vary by at most $0.15\%$ (R2 $p_1$) and the proxies by less than $3\%$. Even for $\delta=10^{-2}$, the changes remain below $1.5\%$. Consequently, the depth of the minima discussed in Sec.~\ref{sec:TOV} is immaterial for the spectrum.

Shifting the endpoints, by contrast, changes the low-order pressure modes substantially. For $x_+\to x_++0.15$, the R1 $p_3$ frequency decreases by $11.8\%$ and the R2 $p_1$ frequency by $9.7\%$, while the $f$ modes change by $1.9\%$ and $2.5\%$. The proxies respond even more
strongly; for instance, the $p_2$ proxy of R1 rises from $0.030$ to $0.143$. These changes are not caused by a nonlinear amplification: the response is linear for small shifts (about $-0.9\%$ in the R2 $p_1$ frequency per $0.01$ in $x_+$) and saturates for larger ones.
They arise because a small shift in $x_+$ replaces the core branch by the Hermite polynomial over a large fraction of the star, as the central densities lie close to $x_+$ ($x_{1.4}=1.41$ against $x_+=1.348$ in R1). For R1 with $x_+\to x_++0.05$, $r_+/R$ drops from
$0.43$ to $0.12$, while $x_+\to x_++0.15=1.498$ exceeds $x_{1.4}=1.41$ ($r_+/R\to 0$), replacing the vdW core branch entirely by the Hermite polynomial across the $1.4\,M_\odot$ interior.

A consequence for Sec.~\ref{sec:QNM_results} is that the inversion of the $p_2$ frequencies between R1 and R2 is not robust. Under the Cowling approximation, the R2 $p_2$ frequency is $0.30$~kHz lower than that of R1 for the adopted prescription. Increasing only the R2 layer by $0.15$ in $x_+$ reverses the Cowling ordering, leaving R2 $0.13$~kHz higher than R1, while increasing both layers by the same amount further widens the reversed gap to $0.60$~kHz (consistent with reversing the larger $0.61$~kHz full-GR gap of Table~\ref{tab:qnm-four-backgrounds} when both endpoints are shifted).

\subsection{Origin of the sensitivity}

To locate where the frequency changes are generated, we define the dimensionless functional sensitivity kernel
\begin{equation}
K_{c_s^2}(r) \equiv R\,\frac{\delta\ln\omega}{\delta\ln c_s^2(r)},
\qquad
\delta\ln\omega=\int_0^R K_{c_s^2}(r)\,\delta\ln c_s^2(r)\,\frac{dr}{R},
\label{eq:sensitivity_kernel}
\end{equation}
evaluated in $50$ radial bins of width $\Delta r_i$ as $K_{c_s^2}(r_i)\simeq (R/\Delta r_i)\,\partial\ln\omega/\partial\ln c_{s,i}^2$ by perturbing $c_s^2$ solely in equation~\eqref{eq:cowling_system} with the hydrostatic background held fixed (an isolated acoustic-operator test rather than a self-consistent barotropic variation). The integrated kernel
equals the response to a uniform rescaling of $c_s^2$, which provides a check: the bin sums reproduce the uniform response to within
$3\times10^{-3}$. For the R2 pressure modes the uniform response is $0.44$--$0.50$, as expected for acoustic modes, whereas for the $f$
modes it is $\lesssim0.03$ in absolute value. For R1, the $p_1$ and $p_2$ modes respond only partially to compressibility ($0.19$ and
$0.31$), indicating a mixed character.

\begin{figure}[!htbp]
\centering
\includegraphics[width=0.8\textwidth]{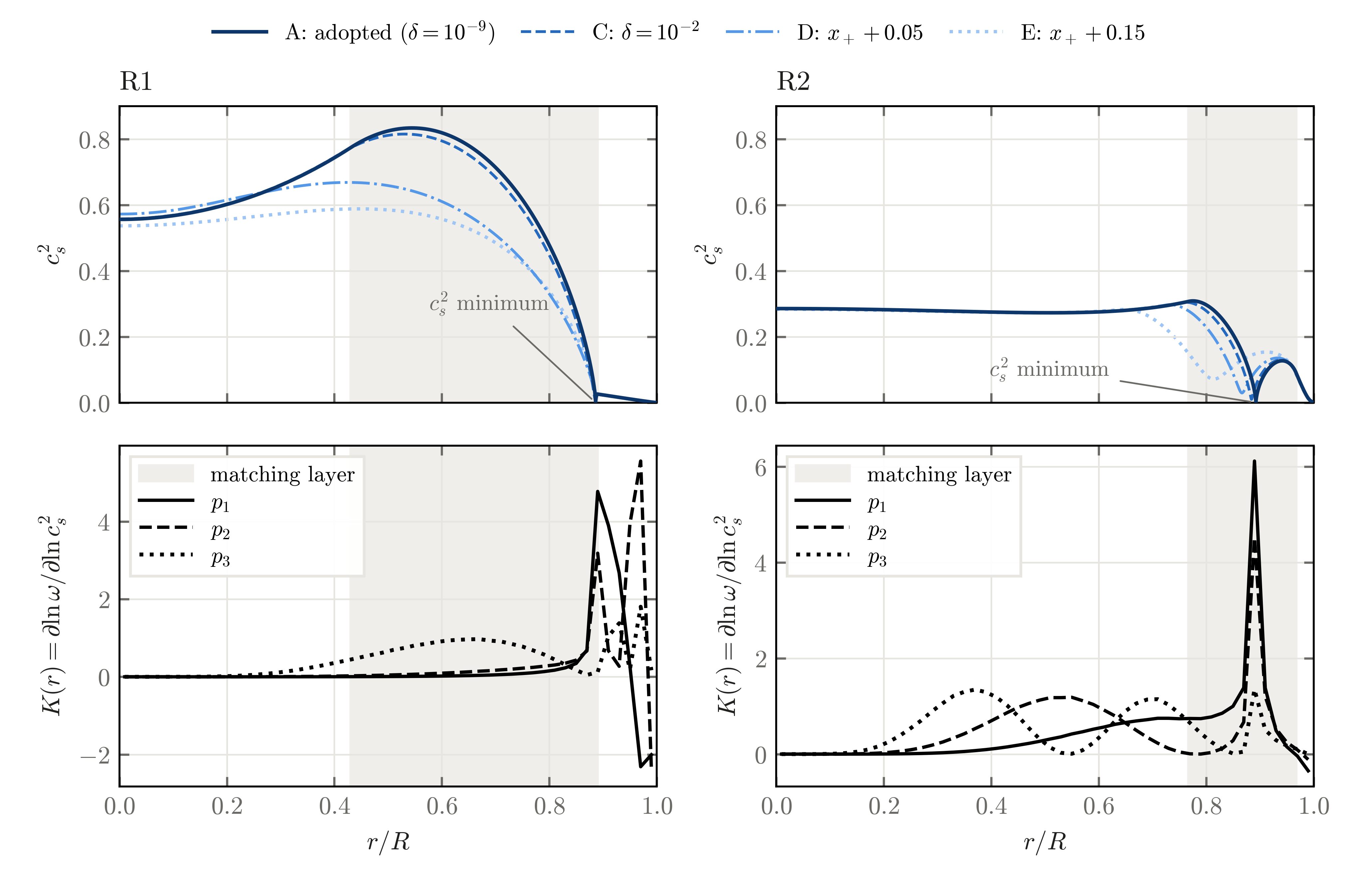}
\caption{Upper panels: squared sound speed $c_s^2$ versus $r/R$ for the adopted prescription (A) and prescriptions C, D, and E in R1 and R2. Lower panels: dimensionless sensitivity kernels $K_{c_s^2}(r)$ of equation~\eqref{eq:sensitivity_kernel} for the pressure modes in prescription A. The shaded band marks the adopted matching layer.}
\label{fig:profiles_kernels}
\end{figure}

Figure~\ref{fig:profiles_kernels} identifies two mechanisms. First, the near-zero minimum of $c_s^2$ corresponds to a radially thin shell: the region with $c_s^2<0.01$ has a thickness of about $10$~m ($0.07\%$ of $R$ in R1 and $0.09\%$ in R2), at $r/R\simeq0.89$ in both
configurations, across which $x$ decreases from $1.31$ to $1.22$ in R2 and from $1.10$ to $1.04$ in R1. Since $dr/dx\propto c_s^2$, a deeper minimum compresses this shell further without changing the density contrast across it, which explains why $\delta$ is immaterial. The layer thus acts as a nearly discontinuous density jump, a structure known to modify the $f$- and $p$-mode spectrum in models with first-order phase transitions~\cite{sotani2002}. Because the Hermite bridge is $C^2$-continuous ($\Delta\varepsilon=0$, $c_s^2\ge\delta>0$ everywhere) and the perturbations obey the same barotropic EOS as the background ($N^2\equiv 0$), neither composition buoyancy $g$-modes nor sharp-interface discontinuity $g$-modes~\cite{sotani2002} are present.

Second, the kernels show where each mode is sensitive. In R2, the $p_1$ and $p_2$ kernels peak sharply at the density jump
($K_{c_s^2}\simeq5.9$ and $4.5$ at $r/R\simeq0.89$). Widening the layer moves the jump inward, to $r/R\simeq0.87$ and $0.82$ for prescriptions D and
E, and reduces its contrast, which explains the large shifts of the R2 $p_1$ frequency. In R1, the minimum stays at $r/R\simeq0.89$, but the
maximum of $c_s^2$ inside the layer decreases from $0.83$ to $0.67$ and $0.59$ for D and E. The R1 $p_3$ kernel extends over
$0.4\lesssim r/R\lesssim0.8$, where $c_s^2$ decreases by $20$--$30\%$, which accounts for its $9$--$12\%$ frequency decrease.
The R1 $p_1$ and $p_2$ kernels are concentrated at $0.89\lesssim r/R\lesssim0.97$, where the sound speed is nearly
unchanged, and these modes vary by less than $5\%$.

In summary, the spectrum exhibits minimal sensitivity to the depth of the $c_s^2$ minima but demonstrates sensitivity, at the several-percent level for the low-order pressure modes, to the precise location of the matching endpoints, which determines the position and contrast of the effective density discontinuity and, in R1, the sound speed across a substantial region of the star. Without a physical criterion to fix the endpoints, this dependence
should be considered a modeling uncertainty inherent to the piecewise construction. 

\bibliographystyle{unsrt}
\bibliography{biblio}

\end{document}